\documentclass{article}
\usepackage{iclr2027_conference,times}

\usepackage{amsmath,amsfonts,bm}

\def\eqref#1{equation~\ref{#1}}

\def\plaineqref#1{\ref{#1}}

\def\1{\bm{1}}

\DeclareMathAlphabet{\mathsfit}{\encodingdefault}{\sfdefault}{m}{sl}
\SetMathAlphabet{\mathsfit}{bold}{\encodingdefault}{\sfdefault}{bx}{n}

\newcommand{\R}{\mathbb{R}}

\newcommand{\defX}{\bm{x}}
\newcommand{\refX}{\mathbf{X}}
\newcommand{\dofs}{\mathbf{z}}
\newcommand{\W}{\bm{W}}
\newcommand{\dofsMat}{\mathbf{Z}}
\newcommand{\flatten}{\text{\normalfont\bfseries flat}}
\newcommand{\mass}{\mathbf{M}}
\newcommand{\NumHandle}{m}
\newcommand{\Params}{\theta}
\newcommand{\DeformationMap}{\phi}
\newcommand{\MaterialEnergy}{\Psi}
\newcommand{\ElasticPotential}{E_{\textrm{pot}}}
\newcommand{\NDist}{\mathcal{N}}
\newcommand{\Domain}{\Omega}

\usepackage{amsmath}
\usepackage{amssymb}
\usepackage{booktabs}
\usepackage{multirow}
\usepackage{graphicx}
\usepackage{wrapfig}
\usepackage{xcolor}
\definecolor{flodarkpurple}{rgb}{0.288,0.1196,0.7}
\usepackage{hyperref}
\hypersetup{
    pdftitle={NeuralCut: Data-Free Learning of Neural Reduced-Order Cut Simulation},
    pdfauthor={Yuanhang Lei, Zixuan Wang, BaoFei Liu, Minghao Feng, Caoliwen Wang, Peter Yichen Chen, Siyuan Huang, Ruizhen Hu, Hujun Bao, Zhaopeng Cui},
    colorlinks=true,
    citecolor=flodarkpurple,
    linkcolor=red,
    urlcolor=magenta
}
\usepackage{url}

\definecolor{myGreen}{rgb}{0, 0.6, .3}
\definecolor{myRed}{rgb}{0.8, .2, .2}
\newcommand{\zhpcui}[1]{\textcolor{black}{#1}} 

\newlength{\mainOriginalAboveCaptionSkip}
\newlength{\mainOriginalBelowCaptionSkip}
\newlength{\mainOriginalTextFloatSep}
\newlength{\mainOriginalInTextSep}
\newlength{\mainOriginalFloatSep}
\newlength{\mainOriginalAboveDisplaySkip}
\newlength{\mainOriginalBelowDisplaySkip}
\newlength{\mainOriginalAboveDisplayShortSkip}
\newlength{\mainOriginalBelowDisplayShortSkip}
\title{NeuralCut: Data-Free Learning of Neural\\Reduced-Order Cut Simulation}

\author{%
Yuanhang Lei$^{1,2,*}$\quad Zixuan Wang$^{3,*}$\quad BaoFei Liu$^{1,*}$\quad Minghao Feng$^{1}$\quad Caoliwen Wang$^{4}$\\[2pt]
\bfseries Peter Yichen Chen$^{4}$\quad Siyuan Huang$^{2}$\quad Ruizhen Hu$^{5}$\quad Hujun Bao$^{1}$\quad Zhaopeng Cui$^{1,\dagger}$\\[4pt]
{\normalfont\small $^{1}$State Key Laboratory of CAD\&CG, Zhejiang University}\\
{\normalfont\small $^{2}$Beijing Institute for General Artificial Intelligence (BIGAI)\quad $^{3}$Tianjin University}\\
{\normalfont\small $^{4}$University of British Columbia (UBC)\quad $^{5}$Shenzhen University}\\[2pt]
{\normalfont\small $^{*}$Equal contribution\qquad $^{\dagger}$Corresponding author}
}

\iclrfinalcopy
\begin{document}

\setlength{\mainOriginalAboveDisplaySkip}{\abovedisplayskip}
\setlength{\mainOriginalBelowDisplaySkip}{\belowdisplayskip}
\setlength{\mainOriginalAboveDisplayShortSkip}{\abovedisplayshortskip}
\setlength{\mainOriginalBelowDisplayShortSkip}{\belowdisplayshortskip}
\setlength{\abovedisplayskip}{0.2em}
\setlength{\belowdisplayskip}{0.2em}

\maketitle
\lhead{Accepted as a conference paper at ICLR 2027}
\vspace{-\baselineskip}

\begin{figure}[h]
    \centering
    \includegraphics[width=\textwidth,pagebox=cropbox]{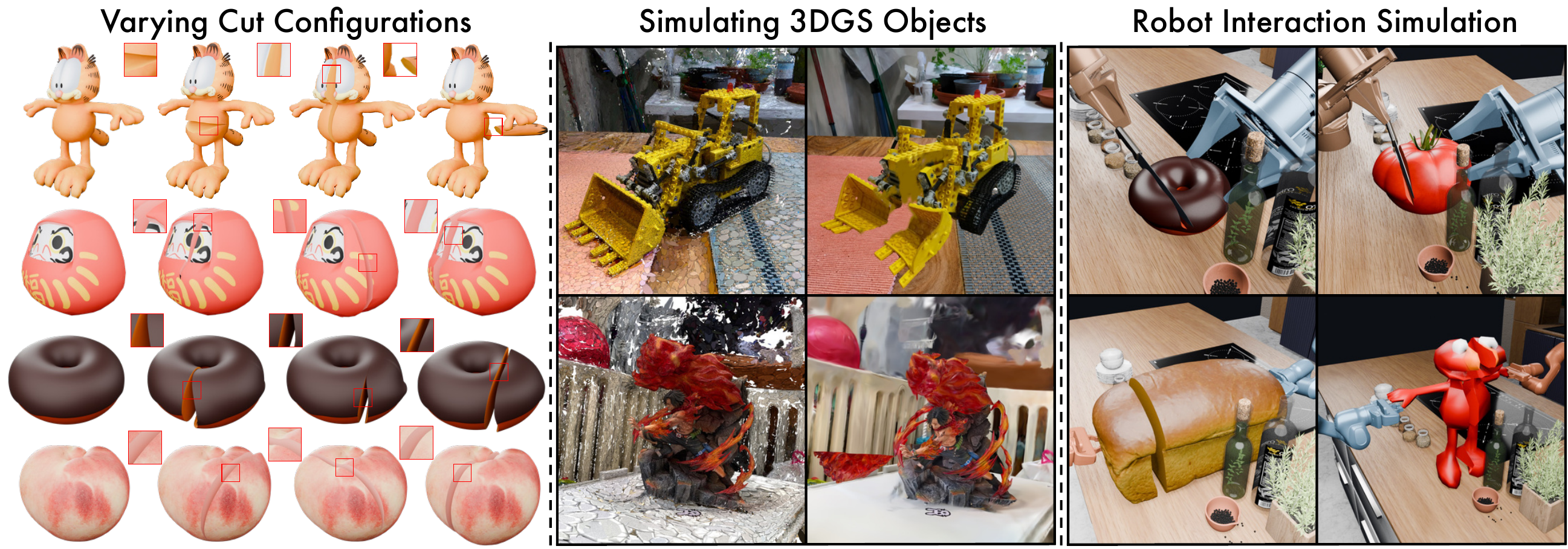}
    \caption{NeuralCut is a data-free learning framework for real-time
    reduced-order cut simulation of deformable 3D objects. Left: we show cut
    simulation under varying cut configurations. Middle: we apply our method
    to objects represented by 3D Gaussian Splatting (3DGS). Right: we demonstrate
    the application of our method to robot interaction simulation.}
    \label{fig:teaser}
\end{figure}

\vspace{0.6em}
\begin{abstract}
Cutting deformable objects is common in daily life, but the resulting displacement discontinuities pose significant challenges for reduced-order simulation.
We introduce NeuralCut, a novel data-free learning framework for reduced-order cut simulation of deformable 3D objects.
NeuralCut uses neural skinning to represent full-space deformation in a compact subspace.
To represent cut-induced displacement discontinuities, we develop a geometry-derived lifting-and-restriction formulation that augments spatial coordinates with a cut-dependent scalar lifting coordinate.
This coordinate separates opposite sides of the cut while smoothly vanishing at its boundary, enabling discontinuous deformation across the cut and continuous deformation at the boundary.
We learn the skinning fields through physics-informed self-supervision without costly full-space simulation trajectories.
Our training objective minimizes expected potential energy estimated by cut-aware Monte Carlo importance sampling, promotes distinct weights across the cut through a cross-side jump constraint, and encourages orthogonality among the skinning weight functions.
Experiments demonstrate real-time reduced-order cut simulation across diverse 3D objects and cut configurations, supporting both meshes and Gaussian splats.
We further demonstrate NeuralCut in robot interaction simulation.
Moreover, coupling NeuralCut with a transformer-based model enables cross-object generalization of cut-conditioned \mbox{neural skinning. Project Page: \small\url{https://zju3dv.github.io/NeuralCut/}}
\end{abstract}

\vspace{-0.4em}
\section{Introduction}
\vspace{-0.4em}
\label{sec:introduction}

Cutting deformable objects is widespread in everyday life and plays an
important role in food processing, surgical manipulation, and manufacturing.
Accurately simulating the resulting dynamics across diverse 3D objects would
benefit robotic manipulation, virtual prototyping, and digital
content creation~\citep{lei2026physstudio}. To support
these applications, simulation methods must capture cut-induced displacement
discontinuities under varying cut configurations while remaining
efficient.

Reduced-order modeling (ROM)~\citep{barbivc2005real} accelerates deformable
simulation by evolving low-dimensional subspace coordinates and reconstructing
full-space deformation through a subspace mapping.
To overcome the discretization dependence of classical ROMs, neural ROM
methods~\citep{chen2023crom, chang2023licrom} use continuous neural fields to
parameterize the subspace mapping, but require
precomputed simulation trajectories for training.
Simplicits~\citep{modi2024simplicits} instead introduces a data-free formulation that adopts
Linear Blend Skinning (LBS) to construct the deformation subspace mapping and learns
continuous neural skinning weight functions through self-supervised, physics-informed optimization.
Despite these advances, continuous subspace mappings cannot represent
cut-induced displacement discontinuities.
Recently, WindLifter~\citep{chang2025windlifter} augments spatial coordinates with the generalized winding number to represent such
discontinuities over 2D domains.
Nevertheless, reduced-order simulation of cut 3D objects remains an open challenge. 
These limitations raise a central question: \emph{How can we
develop a discretization-agnostic neural reduced-order representation for 3D
cut simulation that captures cut-induced displacement discontinuities and can be learned in a data-free manner?}

We introduce NeuralCut, a data-free learning framework for
neural reduced-order cut simulation of 3D objects (Fig.~\ref{fig:teaser}). Specifically, we adopt a neural skinning-based reduced-order
formulation~\citep{modi2024simplicits}. 
For cut simulation, a requirement is that the deformation subspace mapping can represent
displacement discontinuities across the cut surface while remaining continuous
at the cut-surface boundary for finite cuts. However, standard neural fields conditioned solely on spatial coordinates remain
continuous and cannot represent such discontinuities. We therefore introduce a
geometry-derived lifting-and-restriction formulation that augments
spatial coordinates with a cut-dependent scalar lifting coordinate.
This coordinate takes distinct values across the cut surface
and smoothly vanishes at the cut-surface boundary. When
restricted to the lifted domain, a neural field conditioned on a positional
encoding of the scalar lifting coordinate defines a discretization-agnostic deformation
subspace mapping that can represent cut-induced displacement discontinuities.

\zhpcui{However, learning this cut-conditioned representation without full-space simulation trajectories remains non-trivial.}
In prior data-free learning formulations~\citep{modi2024simplicits}, deformation
representations are learned through potential-energy and orthogonality objectives
estimated using uniform Monte Carlo samples over the spatial domain.
Cut-conditioned learning introduces two additional
challenges: First, this uniform sampling may
provide insufficient coverage near the cut surface, where the prescribed cut
most strongly influences the neural skinning fields. Second, although
the lifted representation makes the prescribed discontinuity representable,
these objectives do not enforce it, so training may collapse to
a degenerate solution that remains continuous across the cut.
To overcome these challenges, we introduce cut-aware importance sampling to
increase sampling near the cut surface while preserving unbiased potential-energy
estimation, and a cross-side jump constraint to explicitly separate the skinning
weight vectors on opposite sides of the cut.
Together, these mechanisms enable data-free learning of cut-conditioned neural skinning fields for reduced-order simulation under varying 3D cut configurations.

Our contributions are: (1) We present
\textbf{NeuralCut}, to our knowledge the first neural reduced-order simulation
framework supporting finite cuts in deformable 3D objects; 
(2) We introduce
a \textbf{Geometry-Derived Lifting-and-Restriction Formulation} that encodes
the cut surface through a scalar lifting coordinate, enabling a neural skinning-based deformation subspace mapping to represent the prescribed
discontinuity while remaining continuous at the cut-surface boundary;
(3) We develop a \textbf{Cut-Aware Data-Free Learning Strategy}
that integrates cut-aware importance sampling for unbiased potential-energy estimation
with a cross-side jump constraint to learn skinning fields with the prescribed discontinuity;
\zhpcui{(4) Experiments demonstrate real-time reduced-order cut simulation across diverse 3D shapes and cut configurations, as well as mesh-free simulation with 3D Gaussians and robot interaction simulation.
A Transformer-based extension further demonstrates cross-object generalization in predicting cut-conditioned skinning weight fields.}

\vspace{-0.8em}
\section{Related Work}
\vspace{-0.6em}

\noindent\textbf{Cutting Simulation of Deformable 3D Objects.}
Traditional cutting simulators explicitly resolve evolving discontinuities
within a spatial discretization~\citep{Wu:2015:CutSurvey}. Mesh-based methods
split, refine, or remesh elements along the
cut~\citep{Bielser:2000:ISSC,Mor:2000:MSTM,Bielser:2003:StateMachine,Busaryev:2013:AFS,Chen:2014:refine,Paulus:2015:VirtualCutting,Areias:2017:SteinerCutting},
whereas virtual-node methods duplicate intersected elements to accommodate
arbitrary cuts~\citep{Molino:2004:VNA,Sifakis:2007:ArbitraryCutting}.
Particle-grid methods such as the Material Point Method (MPM) avoid
remeshing~\citep{jiang2016material}, but their less precise surface
representation can produce numerical fractures and imprecise
cuts~\citep{su2022ulmpm,fan2025hybrid}. The Extended Finite Element Method (XFEM) instead enriches a fixed
background mesh with discontinuous basis
functions~\citep{Moes:1999:XFEM,Jerabkova:2009:XFEMCutting,Kaufmann:2019:enrich,Koschier:2017:RobustXFEM,xfemCutting2024}.
Simulators based on the Finite Element Method (FEM) have also been coupled with robotic
cutting~\citep{Jamdagni:2019:RoboticCutting,heiden2021disect,beltran2024sliceit}.
Nevertheless, existing cutting simulators remain discretization-dependent and
computationally expensive, leaving mesh-free, real-time reduced-order cut
simulation an open challenge.

\vspace{-0.4em}
\noindent\textbf{Neural Reduced-Order Physics Simulation.}
Neural networks have been widely used to accelerate physics-based simulation,
including deformable-body and cloth dynamics~\citep{chen2023crommpm,feng2024nah,lyu2024accelerate,bertiche2022ncs,kair2024neuralclothsim,zhang2024ngdsr},
fluid simulation~\citep{kim2019deep,chu2022physics,deng2023neural,wang2024pict,jain2024neural,tao2024neural},
and collision handling~\citep{romero2021contact,yang2020learning,cai2022csdf}.
Our work is most closely related to neural reduced-order approaches, which
parameterize reduced dynamics or deformation subspace mappings with neural
networks~\citep{holden2019subspace,fulton2019latent,shen2021high,chen2023crom,zong2023neural,chang2023licrom}.
These approaches broadly comprise data-driven methods learned from precomputed
simulation trajectories~\citep{fulton2019latent,shen2021high,chen2023crom,zong2023neural,chang2023licrom}
and data-free methods optimized directly through physical
objectives~\citep{sharp2023data,lyu2024accelerate,modi2024simplicits,wang2024neural,chang2025shape}.
{Differentiable neural reduced-order models also enable tactile perception
and real-to-sim adaptation from visual feedback~\citep{guo2026tactile,cen2026realsimloop}.}
Neural-field formulations provide continuous, discretization-agnostic subspace
mappings, while neural skinning formulations employ Linear Blend Skinning (LBS) to construct compact
deformation subspaces~\citep{modi2024simplicits,Xiang_2026_CVPR,lei2026physskin,lei2026physskinplus}.
Recently, WindLifter~\citep{chang2025windlifter} augments spatial coordinates with the generalized winding number to represent cut-induced discontinuities, but is
limited to 2D domains. Related lifting-based formulations encode boundary
conditions~\citep{liao2026boundary} and gradient discontinuities~\citep{liu2025discontgrad}. 
Despite these advances, neural reduced-order cut simulation of deformable 3D objects remains an open challenge.

\vspace{-0.6em}
\section{Method}
\vspace{-0.5em}
\label{sec:method}

\begin{figure}[t]
    \vspace{-1.6em}
    \centering
    \includegraphics[width=\textwidth]{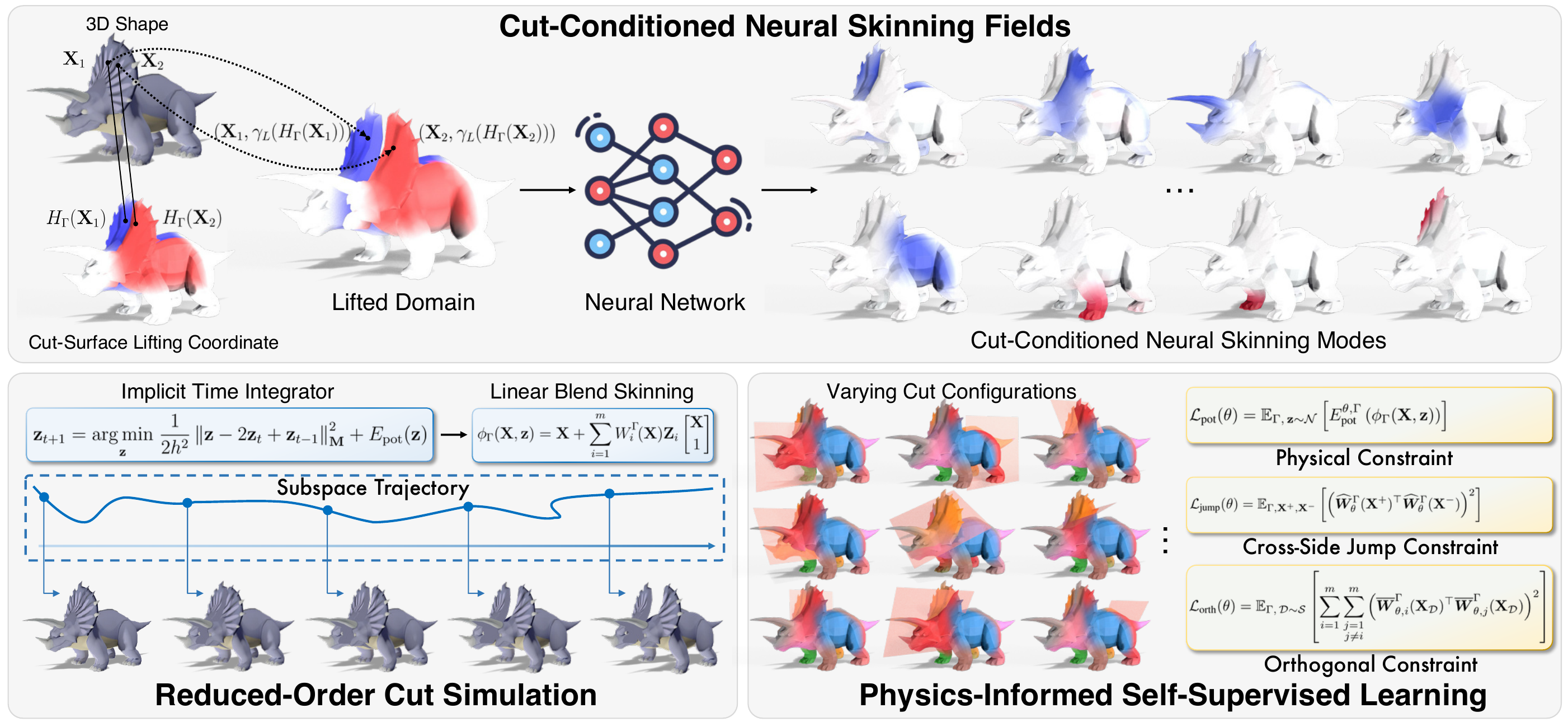}
    \caption{We augment the 3D spatial coordinates with a cut-dependent scalar lifting coordinate to represent cut-induced displacement discontinuities. The neural field maps the lifted input to cut-conditioned neural skinning modes. A physics-informed self-supervised learning strategy optimizes the neural field under physical, cross-side jump, and orthogonal constraints, enabling real-time reduced-order cut simulation under varying cut configurations.}
    \label{fig:pipeline}
    \vspace{0em}
\end{figure}

\noindent NeuralCut is a data-free learning framework for neural reduced-order
simulation of 3D objects under varying cut configurations. As shown in
Fig.~\ref{fig:pipeline}, we first represent
full-space deformation using a few affine skinning handle
transformations, defining a compact subspace for efficient
implicit time integration.
{These transformation parameters serve as the reduced coordinates,
whose evolution determines the deformation of the entire object}
(Sec.~\ref{sec:reduced_simulation}). To represent
displacement discontinuities across finite cuts, we introduce a
geometry-derived lifting-and-restriction formulation. The lifting augments spatial coordinates with a cut-dependent scalar lifting
coordinate that separates opposite cut sides and smoothly vanishes at the
cut-surface boundary. Restricting a continuous neural field to the resulting
lifted domain yields cut-conditioned
skinning weight functions that can represent discontinuities across the cut
(Sec.~\ref{sec:cut_lifting}). We learn these fields through
physics-informed self-supervision. Building on elastic potential energy
minimization and orthogonality among skinning weight functions, we introduce
cut-aware importance sampling to concentrate Monte Carlo samples near the cut
surface and a cross-side jump constraint to promote separation between skinning
weight vectors across the cut (Sec.~\ref{sec:physics_informed_learning}).

\vspace{-0.6em}
\subsection{Neural Skinning-Based Reduced-Order Simulation}
\vspace{-0.5em}
\label{sec:reduced_simulation}

We consider a deformable 3D object occupying a reference domain
$\Domain\subset\R^{3}$ with a cut surface $\Gamma$.
To model its full-space deformation within a reduced-order subspace, following
Simplicits~\citep{modi2024simplicits}, we represent the deformation map
$\defX=\DeformationMap_{\Gamma}(\refX,\dofs)$ as a weighted sum of
$\NumHandle$ affine transformations applied to the undeformed position:
\begin{equation}
    \DeformationMap_{\Gamma}(\refX,\dofs)
    =
    \refX
    +
    \sum_{i=1}^{\NumHandle}
    \W_{i}^{\Gamma}(\refX)\,
    \dofsMat_{i}
    \begin{bmatrix}
        \refX\\
        1
    \end{bmatrix},
    \label{eq:skinning_map}
\end{equation}
where $\refX\in\Domain$ and $\defX\in\R^{3}$ are the undeformed and deformed
positions, respectively, $\NumHandle$ is the number of skinning handles,
and $\W_{i}^{\Gamma}:\Domain\rightarrow\R$ is the skinning weight function
associated with handle $i$.
{At each spatial point, the skinning weights determine how the handle
transformations contribute to its displacement.}
The superscript $\Gamma$ indicates that the skinning weights depend on the cut surface.
Each $\dofsMat_{i}\in\R^{3\times4}$ denotes the affine transformation of
handle $i$.
Collecting these transformations as
$\dofsMat=(\dofsMat_{1},\ldots,\dofsMat_{\NumHandle})$, we define the
reduced-order subspace coordinates as
$\dofs=\flatten(\dofsMat)\in\R^{12m}$.

With this skinning-based subspace representation, we update the subspace
coordinates using standard implicit time integration~\citep{li2026physics}:
\begin{equation}
    \dofs_{t+1}
    =
    \arg\min_{\dofs}\;
    \frac{1}{2h^{2}}
    \left\|
        \dofs-2\dofs_{t}+\dofs_{t-1}
    \right\|_{\mass}^{2}
    +
    \ElasticPotential(\dofs),
    \label{eq:reduced_step}
\end{equation}
where $h$ is the time-step size, $\mass$ is the reduced mass matrix, and the
elastic potential energy is
$\ElasticPotential(\dofs):=\ElasticPotential(\DeformationMap_{\Gamma}(\refX,\dofs))=\int_{\Domain}\MaterialEnergy\!\left(F_{\Gamma}(\refX,\dofs)\right)\,\mathrm{d}\refX$.
Here, $\MaterialEnergy$ is a hyperelastic energy density, and the deformation
gradient $F_{\Gamma}=\partial\DeformationMap_{\Gamma}/\partial\refX$ is evaluated on each cut side.
This optimization can be solved using standard Newton-based
methods~\citep{nocedal2006numerical}.
Since the dimensionality of the reduced subspace is significantly smaller
than that of the full space, the optimization in
Eq.~(\plaineqref{eq:reduced_step}) converges rapidly~\citep{benchekroun2023fast}, thereby enabling real-time physics-based
simulation.

\vspace{-0.6em}
\subsection{Cut-Surface Lifting and Restriction}
\vspace{-0.5em}
\label{sec:cut_lifting}

A finite cut permits a displacement discontinuity across the cut surface.
Standard neural fields conditioned solely on spatial coordinates cannot
represent this discontinuity.
Inspired by the lifting-and-restriction view of
WindLifter~\citep{chang2025windlifter} and
DiscontGrad~\citep{liu2025discontgrad}, we obtain the cut-conditioned neural
skinning fields by restricting a continuous neural field to the lifted domain
defined by $\mathcal{L}_{\Gamma}$.
{Lifting distinguishes opposite cut sides through an additional input
coordinate, allowing the resulting skinning fields to represent discontinuities
across the cut surface.}
We formulate this lifting-and-restriction operation as:
\begin{equation}
    \mathcal{L}_{\Gamma}(\refX)
    =
    \left(
        \refX,
        \gamma_L\!\left(H_{\Gamma}(\refX)\right)
    \right),
    \qquad
    \W_{\Params}^{\Gamma}(\refX)
    =
    \widetilde{\W}_{\Params}
    \!\left(\mathcal{L}_{\Gamma}(\refX)\right),
    \label{eq:lift_and_restrict}
\end{equation}
where
$\mathcal{L}_{\Gamma}:
\Domain\rightarrow\Domain\times\R^{2L}$
is the encoded lifting operator,
$H_{\Gamma}:\Domain\rightarrow\R$ is a non-learned scalar lifting coordinate constructed
explicitly from the cut surface, and
$\gamma_L:\R\rightarrow\R^{2L}$ is its positional encoding.
$\widetilde{\W}_{\Params}:
\Domain\times\R^{2L}\rightarrow\R^{\NumHandle}$
is a continuous neural field whose restriction through
$\mathcal{L}_{\Gamma}$ yields the cut-conditioned neural skinning fields
$\W_{\Params}^{\Gamma}:
\Domain\rightarrow\R^{\NumHandle}$.
Unlike WindLifter~\citep{chang2025windlifter}, which directly appends a
scalar lifting coordinate, we condition the shared neural field on a multi-frequency
positional encoding of $H_{\Gamma}(\refX)$:
\begin{equation}
    \gamma_L(p)
    =
    \left(
        \sin(2^{k}p),\,
        \cos(2^{k}p)
    \right)_{k=0}^{L-1},
    \label{eq:lift_positional_encoding}
\end{equation}
where $p=H_{\Gamma}(\refX)$ denotes the scalar lifting coordinate and $L$ is
the number of frequency bands.
This encoding helps the shared neural field adapt to varying cut configurations
rather than converge to a cut-insensitive solution.
By mapping opposite sides of the cut to distinct lifted inputs,
$\mathcal{L}_{\Gamma}$ allows the skinning fields $\W_{\Params}^{\Gamma}$
to be discontinuous across $\Gamma$ in the reference domain.
Through Eq.~(\plaineqref{eq:skinning_map}), these skinning fields allow the
deformation map to represent displacement discontinuities.

\begin{figure}[t]
    \vspace{-3.3em}
    \centering
    \includegraphics[width=\linewidth]{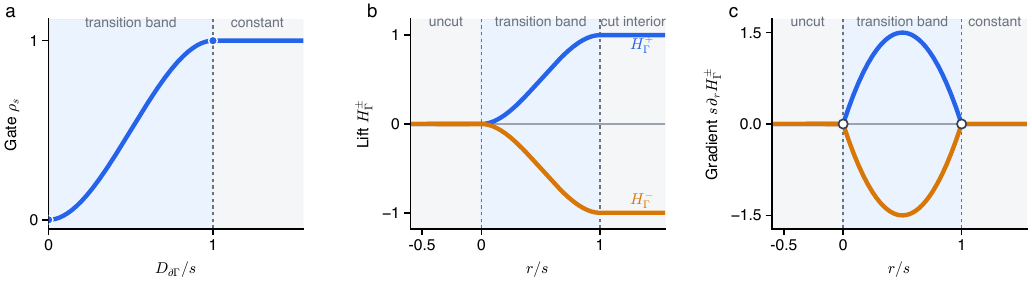}
    \caption{
        \textbf{Smooth cut-surface lifting profile.}
        (a) Smooth gate $\rho_s$ defined in Eq.~(\plaineqref{eq:cut_lift}).
        (b) Lifting profiles $H_{\Gamma}^{\pm}(r)=\pm\rho_s(\max(r,0))$
        on opposite sides of the cut surface.
        Here, $r$ is a signed coordinate across $\partial\Gamma$,
        with $r\leq0$ denoting the uncut region.
        (c) Normalized gradients $s\,\partial_r H_{\Gamma}^{\pm}$.
    }
    \label{fig:cut_surface_lift_profile}
    \vspace{-0.5em}
\end{figure}

We construct $H_{\Gamma}$ directly from the cut surface $\Gamma$ and its
boundary $\partial\Gamma$.
For an input coordinate $\refX$, we first find its closest point on $\Gamma$:
\begin{equation}
    \mathbf{p}_{\Gamma}(\refX)
    =
    \arg\min_{\mathbf{p}\in\Gamma}
    \left\|\refX-\mathbf{p}\right\|_{2}.
    \label{eq:cut_closest_point}
\end{equation}
Using the oriented normal $\mathbf{n}_{\Gamma}$ at the closest point,
we define a signed normal coordinate
$\delta_{\Gamma}:\Domain\rightarrow\R$ and a binary side indicator
$\sigma_{\Gamma}$:
\begin{equation}
    \delta_{\Gamma}(\refX)
    =
    \mathbf{n}_{\Gamma}
    \!\left(\mathbf{p}_{\Gamma}(\refX)\right)^{\top}
    \left(\refX-\mathbf{p}_{\Gamma}(\refX)\right),
    \qquad
    \sigma_{\Gamma}(\refX)
    =
    \operatorname{sgn}\!\left(\delta_{\Gamma}(\refX)\right).
    \label{eq:side_function}
\end{equation}
The regions $\delta_{\Gamma}(\refX)>0$ and
$\delta_{\Gamma}(\refX)<0$ define $\Domain_{\Gamma}^{+}$ and
$\Domain_{\Gamma}^{-}$, respectively.
Using $\sigma_{\Gamma}$ as the lifting coordinate would therefore induce a constant
separation across the cut surface.
However, a finite cut surface is bounded by $\partial\Gamma$.
Extending this separation beyond the cut-surface boundary would also separate
points in the uncut region, whereas abruptly truncating it at $\partial\Gamma$
would introduce an artificial discontinuity in the lifting coordinate.
To localize the separation to the cut surface, we measure the distance from
the closest surface point to the cut-surface boundary:
\begin{equation}
    D_{\partial\Gamma}(\refX)
    =
    \min_{\mathbf{q}\in\partial\Gamma}
    \left\|
        \mathbf{p}_{\Gamma}(\refX)-\mathbf{q}
    \right\|_{2}.
    \label{eq:cut_surface_boundary_distance}
\end{equation}
For a transition width $s>0$, we define a smooth gate $\rho_s$ that attenuates
the side indicator near the cut-surface boundary:
\begin{equation}
    \rho_s(d)
    =
    \begin{cases}
        1, & d\geq s,\\[2pt]
        3\left(\dfrac{d}{s}\right)^{2}
        -
        2\left(\dfrac{d}{s}\right)^{3},
        & 0\leq d<s,
    \end{cases}
    \qquad
    H_{\Gamma}(\refX)
    =
    \sigma_{\Gamma}(\refX)\,
    \rho_s\!\left(D_{\partial\Gamma}(\refX)\right).
    \label{eq:cut_lift}
\end{equation}
$\rho_s$ increases smoothly from zero at the cut-surface boundary to one
at the end of the transition band (Fig.~\ref{fig:cut_surface_lift_profile}(a)). For $D_{\partial\Gamma}(\refX)\geq s$,
$H_{\Gamma}(\refX)=\sigma_{\Gamma}(\refX)$, preserving the separation
between the two sides. Within the transition band, $\rho_s$ smoothly attenuates
both branches of $H_{\Gamma}$ to zero at the cut-surface boundary
(Fig.~\ref{fig:cut_surface_lift_profile}(b)).
This construction yields a lifting profile with a continuous first derivative
through the transition band and across its endpoints
(Fig.~\ref{fig:cut_surface_lift_profile}(c)), avoiding additional gradient jumps
at these junctions while preserving the intended discontinuity across the
cut-surface interior.

\vspace{-0.6em}
\subsection{Physics-Informed Self-Supervised Learning}
\vspace{-0.5em}
\label{sec:physics_informed_learning}

Following the data-free learning formulation of Simplicits~\citep{modi2024simplicits},
we train cut-conditioned neural skinning fields by minimizing the expected
elastic potential energy and encouraging orthogonality among the skinning
weight functions.
However, cut-conditioned learning introduces two additional challenges:
First, uniform Monte Carlo sampling may provide insufficient coverage of the
cut-surface neighborhood, where the prescribed cut most strongly influences
the learned neural skinning fields. Second, although the lifted representation
can represent discontinuities across the cut, the training objectives do not
explicitly enforce them. To address these challenges, we adopt cut-aware
importance sampling for potential-energy estimation and introduce a cross-side
jump constraint to separate skinning weight vectors across the cut.

\vspace{-0.35em}
\noindent\textbf{Physical Constraint.}
To ensure physical plausibility, we construct a low-energy subspace by
minimizing the expected elastic potential energy over sampled subspace
coordinates:
\begin{equation}
    \mathcal{L}_{\text{pot}}(\Params)
    =
    \mathbb{E}_{\Gamma,\,\dofs\sim\NDist}
    \left[\ElasticPotential^{\Params,\Gamma}(\DeformationMap_{\Gamma}(\refX,\dofs))\right],
    \qquad
    \ElasticPotential^{\Params,\Gamma}(\DeformationMap_{\Gamma}(\refX,\dofs))
    =
    \int_{\Domain}
    \MaterialEnergy\!\left(F_{\Gamma}^{\Params}(\refX,\dofs)\right)
    \,\mathrm{d}\refX,
    \label{eq:potential_loss}
\end{equation}
where $\NDist$ denotes a Gaussian distribution over $\R^{12m}$ with zero mean
and covariance $\mu^{2}I_{12m}$, with $\mu=0.2$, and
$\ElasticPotential^{\Params,\Gamma}$ denotes the elastic potential energy
induced by the cut-conditioned neural skinning fields. The expectation is taken
over both the sampled subspace coordinates and the training cut configurations.
In the spatial integral, $\MaterialEnergy$ denotes the hyperelastic energy
density, and $F_{\Gamma}^{\Params}$ is the deformation gradient induced by
$\W_{\Params}^{\Gamma}$.
To improve sampling coverage near the cut surface, we adopt cut-aware
importance sampling for the spatial integral.
Let
$d_{\Gamma}(\refX)=
\|\refX-\mathbf{p}_{\Gamma}(\refX)\|_{2}$
denote the unsigned distance to the cut surface, and define the cut band and
the remaining domain as:
\begin{equation}
    \mathcal{B}_{\Gamma}^{\varepsilon}
    =
    \left\{
        \refX\in\Domain:
        d_{\Gamma}(\refX)<\varepsilon
    \right\},
    \qquad
    \mathcal{R}_{\Gamma}^{\varepsilon}
    =
    \Domain\setminus\mathcal{B}_{\Gamma}^{\varepsilon},
    \label{eq:cut_sampling_regions}
\end{equation}
where $\varepsilon>0$ is the cut-band width.
For each Monte Carlo batch, we draw
$N_{\mathrm{B}}=N_{\mathrm{R}}=N/2$ samples uniformly from the cut band
$\mathcal{B}_{\Gamma}^{\varepsilon}$ and the remaining domain
$\mathcal{R}_{\Gamma}^{\varepsilon}$, respectively.
Let $\mathcal{S}_{\mathrm{B}}$ and $\mathcal{S}_{\mathrm{R}}$ denote the
corresponding sample sets, and let
$\mathcal{S}=\mathcal{S}_{\mathrm{B}}\cup\mathcal{S}_{\mathrm{R}}$
be the complete spatial sample batch.
We evaluate the potential energy in
Eq.~(\plaineqref{eq:potential_loss}) using the volume-corrected Monte Carlo
estimator:
\begin{equation}
    \widehat{\ElasticPotential}^{\Params,\Gamma}(\DeformationMap_{\Gamma}(\refX,\dofs))
    =
    \frac{
        \left|\mathcal{B}_{\Gamma}^{\varepsilon}\right|
    }{N_{\mathrm{B}}}
    \sum_{\refX_i\in\mathcal{S}_{\mathrm{B}}}
    \MaterialEnergy\!\left(
        F_{\Gamma}^{\Params}(\refX_i,\dofs)
    \right)
    +
    \frac{
        \left|\mathcal{R}_{\Gamma}^{\varepsilon}\right|
    }{N_{\mathrm{R}}}
    \sum_{\refX_i\in\mathcal{S}_{\mathrm{R}}}
    \MaterialEnergy\!\left(
        F_{\Gamma}^{\Params}(\refX_i,\dofs)
    \right),
    \label{eq:importance_mc}
\end{equation}
where $|\cdot|$ denotes volume.
Weighting each region's sample mean by its volume yields an unbiased estimator
of the domain integral, while allocating half of the sampling budget to the
cut band.

\vspace{0em}
\noindent\textbf{Cross-Side Jump Constraint.}
Although the lifted representation can represent discontinuities across the
cut, the learned skinning fields may remain continuous without an explicit
cross-side constraint. To formulate this constraint, we define opposite-side
sample sets by the sign of $H_{\Gamma}$:
\begin{equation}
    \mathcal{S}_{\Gamma}^{\pm}
    =
    \left\{
        \refX\in\mathcal{S}:
        \pm H_{\Gamma}(\refX)>0
    \right\}.
    \label{eq:lift_sign_regions}
\end{equation}
We independently draw random pairs
$(\refX^{+},\refX^{-})\sim
\mathcal{U}(\mathcal{S}_{\Gamma}^{+})
\times\mathcal{U}(\mathcal{S}_{\Gamma}^{-})$.
At each sampled point $\refX$, we $\ell_2$-normalize the skinning weight
vector across handles:
$\widehat{\W}_{\Params}^{\Gamma}(\refX)=
\W_{\Params}^{\Gamma}(\refX)/
\|\W_{\Params}^{\Gamma}(\refX)\|_2$.
We penalize the squared cosine similarity between the normalized weight
vectors of each sampled pair:
\begin{equation}
    \mathcal{L}_{\text{jump}}(\Params)
    =
    \mathbb{E}_{\Gamma,\refX^{+},\refX^{-}}
    \left[
        \left(
            \widehat{\W}_{\Params}^{\Gamma}(\refX^{+})^{\top}
            \widehat{\W}_{\Params}^{\Gamma}(\refX^{-})
        \right)^{2}
    \right].
    \label{eq:jump_loss}
\end{equation}
The jump loss promotes separation between paired skinning weight vectors
across the cut, encouraging distinct deformation responses on its opposite sides.

\vspace{0em}
\noindent\textbf{Orthogonal Constraint.}
To enhance the expressiveness of the reduced subspace, we encourage different
skinning weight functions to be mutually orthogonal~\citep{modi2024simplicits}.
For a training batch
$\mathcal{D}\sim\mathcal{S}$, let $\refX_{\mathcal{D}}$ denote its point matrix
and let
$\W_{\Params}^{\Gamma}(\refX_{\mathcal{D}})
\in\R^{|\mathcal{D}|\times m}$ denote the resulting skinning modes matrix.
We define the orthogonality loss as:
\begin{equation}
    \mathcal{L}_{\text{orth}}(\Params)
    =
    \mathbb{E}_{\Gamma,\,\mathcal{D}\sim\mathcal{S}}
    \left[
        \sum_{i=1}^{\NumHandle}
        \sum_{\substack{j=1\\j\neq i}}^{\NumHandle}
        \left(
            \overline{\W}_{\Params,i}^{\Gamma}
            (\refX_{\mathcal{D}})^{\top}
            \overline{\W}_{\Params,j}^{\Gamma}
            (\refX_{\mathcal{D}})
        \right)^{2}
    \right],
    \label{eq:mode_orthogonality_loss}
\end{equation}
where $\overline{\W}_{\Params,i}^{\Gamma}(\refX_{\mathcal{D}})$ is obtained
by $\ell_2$-normalizing $\W_{\Params,i}^{\Gamma}(\refX_{\mathcal{D}})
\in\R^{|\mathcal{D}|}$, the $i$-th column of the skinning modes matrix,
across samples for training stability~\citep{lei2026physskin}.
The overall objective is:
\begin{equation}
    \mathcal{L}(\Params)
    =
    \lambda_{\text{pot}}\mathcal{L}_{\text{pot}}
    +
    \lambda_{\text{jump}}\mathcal{L}_{\text{jump}}
    +
    \lambda_{\text{orth}}\mathcal{L}_{\text{orth}},
    \label{eq:overall_training_loss}
\end{equation}
where $\lambda_{\text{pot}}$, $\lambda_{\text{jump}}$, and
$\lambda_{\text{orth}}$ balance the corresponding constraints.
However, these constraints often conflict in magnitude and direction,
making naive joint optimization unstable. Following PhysSkin~\citep{lei2026physskin},
we apply ConFIG~\citep{liu2025config} to correct
$\nabla_{\Params}\mathcal{L}_{\text{pot}}$,
$\nabla_{\Params}\mathcal{L}_{\text{jump}}$, and
$\nabla_{\Params}\mathcal{L}_{\text{orth}}$ before each parameter update,
to mitigate gradient conflicts during joint optimization.
Finally, the learned fields define a compact, cut-conditioned subspace for implicit
time integration in Eq.~(\plaineqref{eq:reduced_step}), enabling reduced-order
simulation of 3D objects under varying cut configurations.

\begin{figure*}[!t]
    \vspace{-3.2em}
    \centering
    \includegraphics[width=\textwidth]{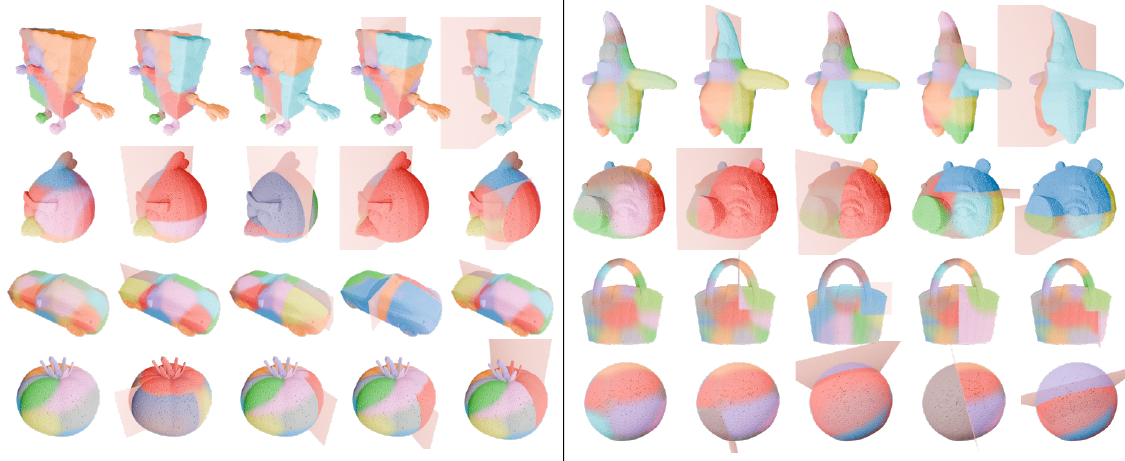}
    \caption{Cut-conditioned neural skinning modes under varying cut configurations.
    We visualize these modes by blending their assigned colors according to the skinning weights.}
    \label{fig:cut_skinning_modes}
    \vspace{0.1em}
    \centering
    \includegraphics[width=\textwidth]{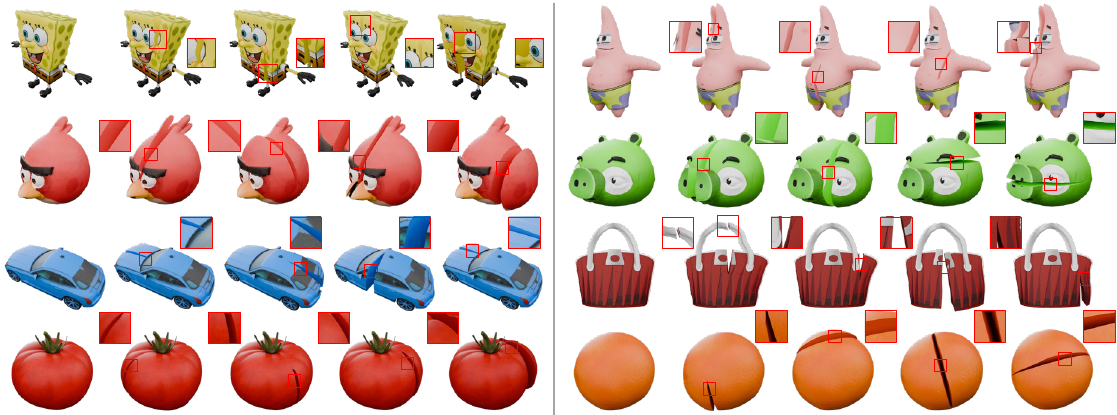}
    \caption{Qualitative results on reduced-order cut simulation under varying
    cut configurations. \textbf{Please refer to the supplementary video for dynamic results.}}
    \label{fig:mesh_cut_simulation}
    \vspace{-0.3em}
\end{figure*}

\vspace{0em}
\section{Experiments}
\vspace{0em}

\subsection{Implementation Details}
\vspace{0em}

All experiments are conducted on a single NVIDIA RTX 4090 GPU. NeuralCut is
implemented in PyTorch and trained using the Adam optimizer.
{We use NVIDIA Warp~\citep{macklin2022warp} for GPU-accelerated
Monte Carlo sampling and elastic potential energy evaluation.} For each 3D object,
we recenter and normalize its geometry to the bounding volume $[-1,1]^3$.
Preprocessing details are provided in Appendix~\ref{app:data_preprocessing}. We
use a 6-layer, 512-channel ResNet with ELU activations to parameterize the neural
skinning field. The positional encoding in
Eq.~(\plaineqref{eq:lift_positional_encoding}) uses $L=8$ frequency bands. We
set the cut-band width to $\varepsilon=0.1$ and the transition width of the
smooth gate $\rho_s$ to $s=0.05$. The objective weights are
$\lambda_{\text{pot}}=1.0$, $\lambda_{\text{jump}}=10^{6}$, and
$\lambda_{\text{orth}}=10^{6}$. NeuralCut requires only spatial samples from the
reference domain $\Domain$, without assuming a particular spatial
discretization. We uniformly pre-sample a set of points from $\Domain$ for
Monte Carlo integration~\citep{modi2024simplicits}.
{At each training iteration, we generate a planar cut by randomly sampling
its center within the object, plane orientation, and finite extent.}
We partition the pre-sampled points according to the cut band and the remaining
domain, and uniformly sample 4,096 points from each region. We estimate the elastic potential energy
with the volume-corrected Monte Carlo estimator in
Eq.~(\plaineqref{eq:importance_mc}).

\vspace{0em}
\subsection{Evaluation of Reduced-Order Cut Simulation}
\vspace{-0.1em}

\leavevmode
\begin{wrapfigure}[13]{r}{0.50\textwidth}
    \vspace{-0.5em}
    \centering
    \includegraphics[width=\linewidth,pagebox=cropbox]{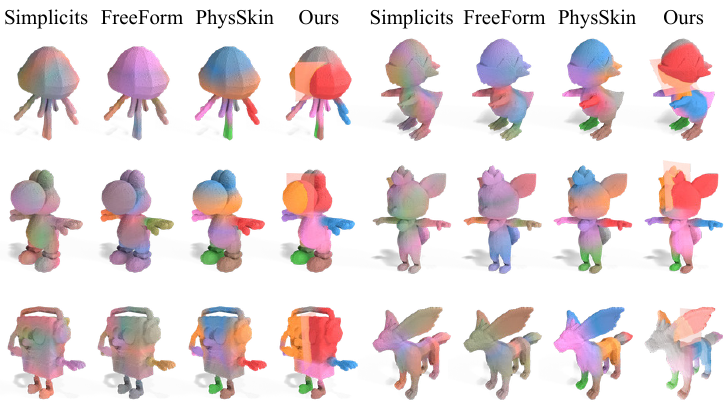}
    \vspace{-1.3em}
    \caption{\centering Comparison of skinning modes with data-free neural skinning baselines.}
    \label{fig:skinning_baseline_comparison}
\end{wrapfigure}
\noindent\textbf{Baselines.}
Our first baseline group comprises data-free neural
skinning-based reduced-order methods: Simplicits~\citep{modi2024simplicits},
FreeForm~\citep{Xiang_2026_CVPR}, and PhysSkin~\citep{lei2026physskin}.
To our knowledge, NeuralCut is the first neural reduced-order simulation framework
supporting finite cuts in deformable 3D objects. These baselines cannot simulate cuts; we compare skinning modes rather than cut simulation accuracy.
Full-space baselines include solvers based on the Finite Element Method
(FEM)~\citep{heiden2021disect} and the Material Point Method
(MPM)~\citep{koh2026culinarycut}. We use high-accuracy FEM as the gold-standard
reference for simulation accuracy.
Appendix~\ref{app:baseline_methods} details their cut representations and evolution.

\setlength{\textfloatsep}{8pt} 

\begin{table}[t]
    
    \centering
    \setlength{\abovecaptionskip}{0pt}
    \setlength{\belowcaptionskip}{3pt}
    \caption{{Cut simulation accuracy relative to the Finite Element Method
    (FEM)~\citep{heiden2021disect}.}}
    \label{tab:simulation_accuracy}
    \small
    \setlength{\tabcolsep}{2pt}
    \renewcommand{\arraystretch}{1.10}
    \begin{tabular*}{\textwidth}{@{\extracolsep{\fill}}ll*{9}{r}@{}}
        \toprule
        Metric & Method & Orange & Car & Sponge & Starfish & Bird & Pig & Bag & Tomato & Average \\
        \midrule
        \multirow{2}{*}{\shortstack{NMSE $\downarrow$\\($\times10^{-3}$)}} & MPM & 15.825 & 9.918 & 7.940 & 4.328 & 3.240 & 19.765 & 6.785 & 16.436 & 10.530 \\
         & Ours & \textbf{1.684} & \textbf{2.546} & \textbf{0.011} & \textbf{0.440} & \textbf{0.117} & \textbf{0.965} & \textbf{0.960} & \textbf{1.133} & \textbf{0.982} \\
        \midrule
        \multirow{2}{*}{\shortstack{RDE $\downarrow$\\(\%)}} & MPM & 11.844 & 9.687 & 7.414 & 6.071 & 5.112 & 10.521 & 7.504 & 11.616 & 8.721 \\
         & Ours & \textbf{3.898} & \textbf{4.478} & \textbf{0.293} & \textbf{1.669} & \textbf{0.704} & \textbf{2.404} & \textbf{2.663} & \textbf{2.965} & \textbf{2.384} \\
        \bottomrule
    \end{tabular*}
\end{table}

\vspace{-0.6em}
\noindent\textbf{Skinning Comparison.}
Fig.~\ref{fig:skinning_baseline_comparison} compares the learned skinning modes.
Designed for uncut elastic objects, the baselines learn spatially continuous
skinning fields without cut conditioning, so their weights remain continuous
across the prescribed cut surface. In contrast, NeuralCut learns cut-conditioned
skinning modes with distinct weight distributions on opposite sides of the cut.

\begin{wrapfigure}{R}{0.50\textwidth}
    \vspace{-0.5em}
    \begin{minipage}{\linewidth}
    \setlength{\abovecaptionskip}{0pt}
    \setlength{\belowcaptionskip}{3pt}
    \expandafter\def\csname @captype\endcsname{table}
\caption{\raggedright Cut simulation runtimes.}
    \label{tab:runtime}

    \centering
    \scriptsize
    \setlength{\tabcolsep}{1.5pt}
    \setlength{\aboverulesep}{0.2ex}
    \setlength{\belowrulesep}{0.2ex}
    \renewcommand{\arraystretch}{1.04}
    \begin{tabular*}{\linewidth}{@{\extracolsep{\fill}}lccccc@{}}
        \toprule
        \multicolumn{1}{c}{\multirow{2}{*}{Object}} &
        \multicolumn{1}{c}{\multirow{2}{*}{\shortstack{\# Simulated\\Vertices (K)}}} &
        \multicolumn{1}{c}{\multirow{2}{*}{\shortstack{Basis Building\\Time (ms)}}} &
        \multicolumn{3}{c}{Time Per Step} \\[-0.1em]
        \cmidrule(lr){4-6}
        & & & Ours & FEM & MPM \\
        \midrule
        Sponge   & 72.5  & 22.6 & \textbf{5.4 ms} & 2.17 s & 2.03 s \\
        Starfish & 96.0  & 27.1 & \textbf{6.9 ms} & 2.28 s & 2.06 s \\
        Bird     & 66.2  & 17.8 & \textbf{7.0 ms} & 2.25 s & 2.07 s \\
        Pig      & 29.3  & 17.2 & \textbf{7.0 ms} & 1.64 s & 2.01 s \\
        Car      & 207.8 & 30.2 & \textbf{8.8 ms} & 3.97 s & 2.29 s \\
        Bag      & 181.2 & 25.4 & \textbf{8.6 ms} & 4.10 s & 2.11 s \\
        Tomato   & 79.4  & 24.3 & \textbf{6.8 ms} & 2.53 s & 2.07 s \\
        Orange   & 46.0  & 19.1 & \textbf{4.3 ms} & 1.86 s & 1.98 s \\
        \bottomrule
    \end{tabular*}

    \end{minipage}
    \par\vspace{0.15em}
    \centering
    \includegraphics[width=\linewidth,pagebox=cropbox]{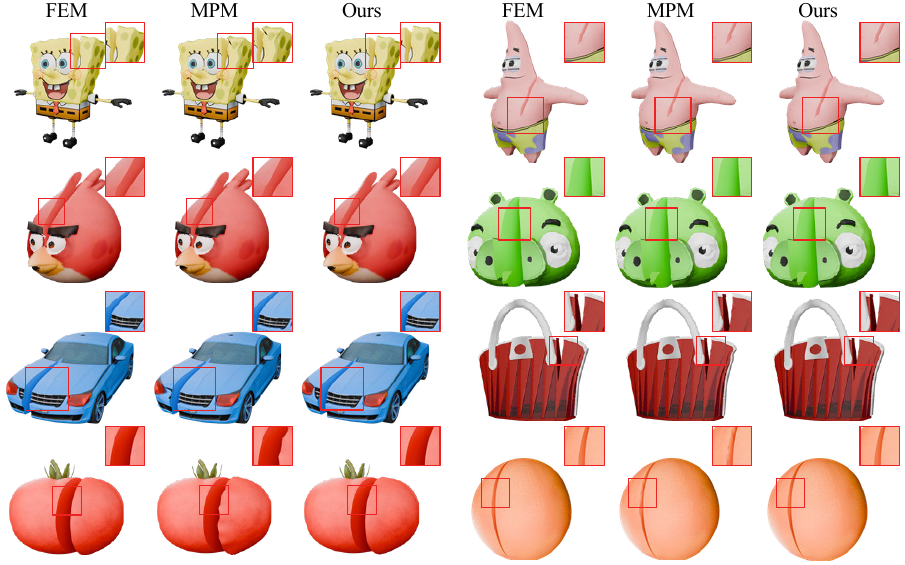}
    \expandafter\def\csname @captype\endcsname{figure}
    \setlength{\abovecaptionskip}{-4pt}
    \setlength{\belowcaptionskip}{0pt}
    \caption{\raggedright Qualitative comparison with full-space FEM and MPM solvers.}
    \label{fig:full_space_comparison}
\end{wrapfigure}
\begin{figure*}[t]
    \centering
    \includegraphics[width=\textwidth]{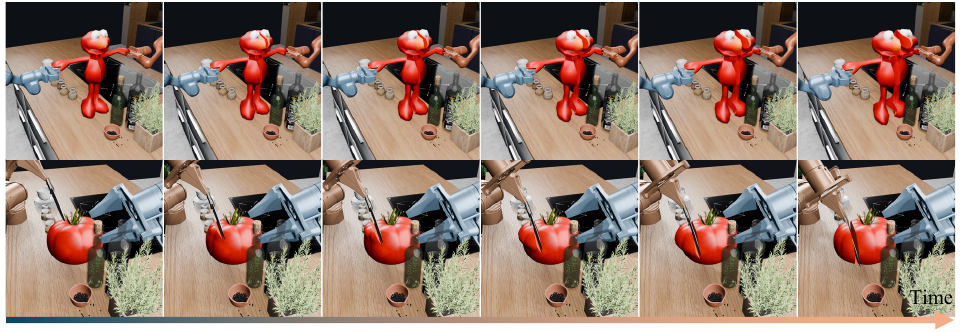}
    \setlength{\abovecaptionskip}{-4pt}
    \setlength{\belowcaptionskip}{0pt}
    \caption{Qualitative results on reduced-order cut simulation coupled with
    robot interaction. \textbf{Please refer to the supplementary video for dynamic results.}}
    \label{fig:robot_simulation}
\end{figure*}

\noindent\textbf{Mesh-Based Cut Simulation.}
We evaluate NeuralCut on synthetic-object meshes~\citep{xu2020rignet,
chang2015shapenet,sketchfab2026}, tetrahedralized with
fTetWild~\citep{hu2020fast} for consistent solver inputs.
FEM uses the resulting tetrahedra as simulation elements, whereas MPM and
NeuralCut use the same vertices as simulation points.
Appendix~\ref{app:data_preprocessing} details the processing of tetrahedra
intersected by the cut surface. We fix a region on one side of the cut and apply
a localized drag force to the opposite side.
Fig.~\ref{fig:full_space_comparison} compares deformations under the same cut
configurations. NeuralCut produces deformation responses consistent with FEM,
whereas MPM occasionally exhibits localized artifacts near the cut surface.
Appendix Fig.~\ref{fig:appendix_fem_mpm} provides additional comparisons.
Tab.~\ref{tab:simulation_accuracy} reports final-state normalized mean squared
error (NMSE) and relative deformation error (RDE).
{We hold out five cut configurations per object for evaluation and
report the average results.}
RDE quantifies the positional discrepancy from FEM relative to the magnitude of
FEM deformation. It is computed as the ratio of the RMS position error to the
RMS FEM displacement from rest, expressed as a percentage.
{NeuralCut achieves better cut simulation accuracy than MPM.}
Tab.~\ref{tab:runtime} reports simulated vertex counts, basis-building time,
and per-step runtimes on identical CPU and GPU hardware.
These results demonstrate NeuralCut's excellent time efficiency.
 Fig.~\ref{fig:cut_skinning_modes} visualizes learned skinning modes, and
Fig.~\ref{fig:mesh_cut_simulation} shows their resulting deformations under varying cuts. Opposite cut sides deform distinctly, while the uncut region remains continuous.
Appendix Figs.~\ref{fig:appendix_fig_gui1} and~\ref{fig:appendix_fig_gui2} show
deformation sequences from real-time interaction in the Polyscope GUI~\citep{polyscope}.
These results show that the representation captures cut-induced displacement
discontinuities in reduced-order simulation.
We also couple NeuralCut with different robot configurations
from RoboTwin~2.0~\citep{chen2025robotwin}
to simulate robotic cutting of deformable objects
(Figs.~\ref{fig:teaser} and~\ref{fig:robot_simulation}), showing its potential
for robot learning in cutting tasks.
Appendix Figs.~\ref{fig:appendix_robot_cut_v2}--\ref{fig:appendix_robot_drag}
show additional robot interactions, with simulation details in
Appendix~\ref{app:robot_interaction}.

\suppressfloats[t]

\begin{figure*}[t]
    \centering
    \includegraphics[width=0.9\textwidth]{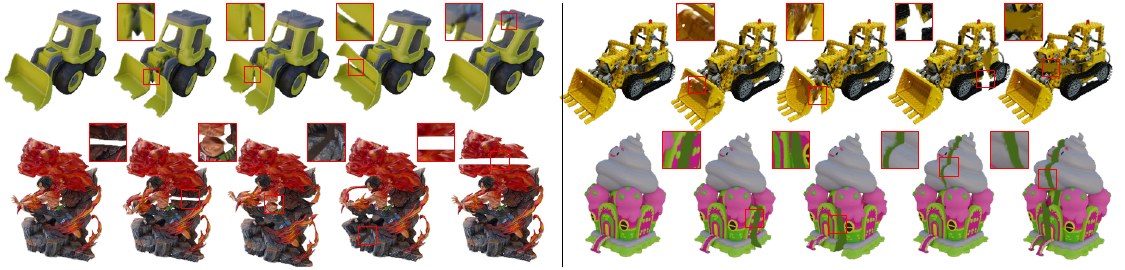}
    \setlength{\abovecaptionskip}{-5pt}
    \setlength{\belowcaptionskip}{0pt}
    \caption{Qualitative results of reduced-order cut simulation for 3DGS
    objects.}
    \label{fig:3dgs_cut_simulation}
\end{figure*}

\vspace{-0.5em}
\noindent\textbf{Simulation with 3DGS Objects.}
To demonstrate the discretization-agnostic formulation of NeuralCut, we apply
NeuralCut to objects represented by 3D Gaussian Splatting
(3DGS)~\citep{kerbl20233dgs}, binding the cut-conditioned neural skinning
fields directly to individual Gaussians. Standard 3DGS reconstruction
may retain redundant internal Gaussians and produce highly
anisotropic or excessively large kernels. We therefore adopt Internal-Free Uniform
Gaussian Regularization~\citep{yang2026megas,lei2026diffwind} to prune these redundant primitives and
constrain kernel anisotropy and scale. During simulation, we apply
EVSplitting~\citep{feng2024evsplitting} to Gaussians intersected by each cut
surface to reduce Gaussian overlap across the cut while preserving their
visual contribution. We then evaluate the neural skinning fields at the
undeformed Gaussian centers and use the resulting weights to update their
centers and covariances from the reduced-order coordinates, while retaining
opacity and spherical harmonic coefficients. Fig.~\ref{fig:3dgs_cut_simulation} shows
the resulting deformations under varying cut configurations, with detailed
object appearance preserved. Appendix~\ref{app:3dgs_simulation}
details Gaussian binding, regularization, and cut-aware splitting.

\begin{figure}[!htbp]
    \centering
    \includegraphics[width=0.84\textwidth]{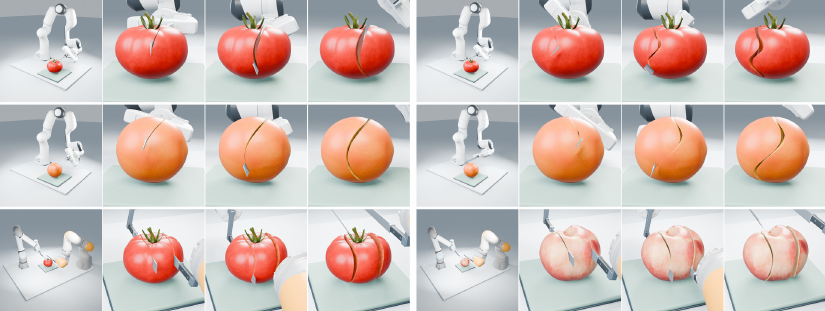}
    \setlength{\abovecaptionskip}{0pt}
    \setlength{\belowcaptionskip}{0pt}
    \caption{{Generalization to curved cuts with robot interaction.
    \textbf{Please refer to the supplementary video for dynamic results.}}}
    \label{fig:curved_cut_generalization}
\end{figure}

\noindent\textbf{Generalization to Curved Cuts.}
NeuralCut generalizes from planar training cuts to curved cut surfaces without
additional training. We construct the lifting coordinate from the curved
surface using the formulation in Sec.~\ref{sec:cut_lifting}.
Fig.~\ref{fig:curved_cut_generalization} shows curved cut simulation coupled with robot interaction.
\par

\begin{figure}[!htbp]
    
    \centering
    \includegraphics[width=0.88\textwidth]{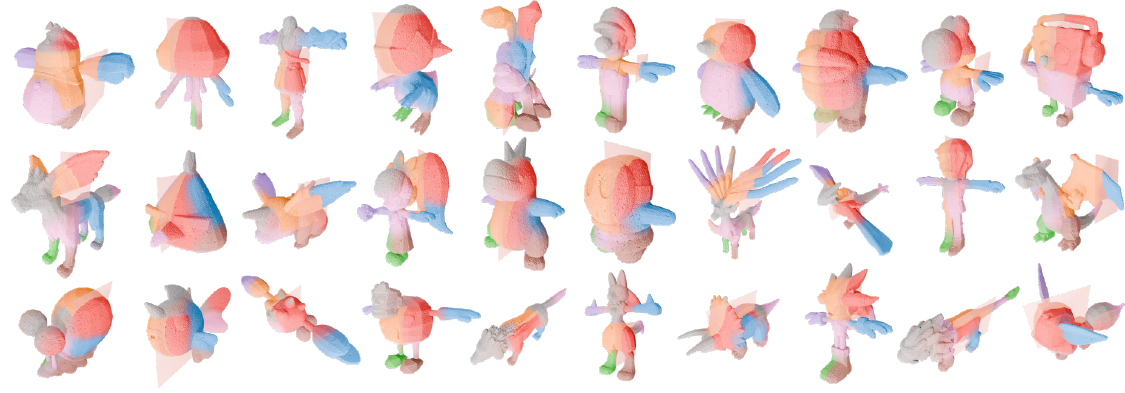}
    \setlength{\abovecaptionskip}{-5pt}
    \setlength{\belowcaptionskip}{0pt}
    \caption{Qualitative results on cross-object generalization using a
    transformer-based model. We visualize cut-conditioned neural skinning modes
    across diverse objects and cut configurations.}
    \label{fig:cross_object_generalization}
\end{figure}

\vspace{-0.22em}
\noindent\textbf{Cross-Object Generalization.}
PhysSkin~\citep{lei2026physskin} uses a transformer-based architecture to learn
neural skinning fields with cross-object generalization. We augment its skinning
decoder with $\gamma_L(H_{\Gamma}(\refX))$ after its final ResNet block and train on
the RigNet dataset~\citep{xu2020rignet} using the data-free objective in
Sec.~\ref{sec:physics_informed_learning}.
Appendix~\ref{app:cross_object_generalization} details the architecture.
Fig.~\ref{fig:cross_object_generalization} and Appendix Fig.~\ref{fig:appendix_skin}
show these skinning modes across objects and cut configurations.

\par
\ifdim\dimexpr\pagegoal-\pagetotal\relax<6\baselineskip
    \newpage
\fi
\vspace{-0.5em}
\subsection{Ablation Studies}
\vspace{-0.35em}

\leavevmode
\begin{wraptable}[5]{r}{0.35\textwidth}
    \vspace{-1.0em}
    \caption{\raggedright Ablation study of smooth lifting for cut-boundary continuity.}
    \label{tab:lift_profile_ablation}
    \centering
    \scriptsize
    \setlength{\tabcolsep}{1.5pt}
    \renewcommand{\arraystretch}{0.9}
    \begin{tabular*}{\linewidth}{@{\extracolsep{\fill}}lc@{}}
        \toprule
        Setting & UCD ($\times 10^{-3}$) $\downarrow$ \\
        \midrule
        Full Model & \textbf{0.194} \\
        w/o Smooth Lifting & 93.676 \\
        \bottomrule
    \end{tabular*}
\end{wraptable}
\noindent\textbf{Cut-Boundary Continuity.}
To evaluate the boundary attenuation in Sec.~\ref{sec:cut_lifting}, we replace
the smooth gate $\rho_s(d)$ with the hard gate $\mathbf{1}_{d>0}$,
retaining zero lifting at the boundary and in the uncut region.
We construct a plane $\Pi_{\Gamma}$ orthogonal to $\Gamma$ at the cut boundary
$\partial\Gamma$ and select cut-side points $\mathcal{Q}_{\Gamma}$ within
$10^{-3}$ of this plane.
We orthogonally project each $\refX\in\mathcal{Q}_{\Gamma}$ onto $\Pi_{\Gamma}$
to obtain $\bar{\refX}$, where $H_{\Gamma}(\bar{\refX})=0$, and define the
Uncut Continuity Discrepancy (UCD):
\begin{equation}
    \mathrm{UCD}=\frac{1}{|\mathcal{Q}_{\Gamma}|}\sum_{\refX\in\mathcal{Q}_{\Gamma}}\left\|\W_{\Params}^{\Gamma}(\refX)-\W_{\Params}^{\Gamma}(\bar{\refX})\right\|_{2}.
    \label{eq:ucd}
\end{equation}
\vspace{-0.2em}%
Tab.~\ref{tab:lift_profile_ablation} shows lower UCD with smooth lifting, supporting continuity at the cut boundary.

\vspace{0.3em}
\begin{table}[!htbp]
\centering
\begin{minipage}[t]{0.48\textwidth}
    \vspace{0pt}
    \setlength{\abovecaptionskip}{0pt}
    \setlength{\belowcaptionskip}{4pt}
    \caption{\raggedright Ablation study of design choices for cross-cut separation.}
    \label{tab:discontinuity_ablation}
    \centering
    \footnotesize
    \setlength{\tabcolsep}{2pt}
    \renewcommand{\arraystretch}{1.15}
    \begin{tabular*}{\linewidth}{@{\extracolsep{\fill}}lcc@{}}
        \toprule
        Setting & CSS ($\times 10^{-3}$) $\downarrow$ & OLS $\downarrow$ \\
        \midrule
        Full Model & \textbf{0.435} & \textbf{0.041} \\
        w/o Pos. Enc. & 6.227 & 0.476 \\
        w/o Smooth Lifting & 7.133 & 0.753 \\
        w/o Cut-Aware Samp. & 0.798 & 0.236 \\
        w/o Jump Constr. & 35.362 & 0.723 \\
        \bottomrule
    \end{tabular*}
\end{minipage}\hfill
\begin{minipage}[t]{0.49\textwidth}
    \vspace{0pt}
    \setlength{\abovecaptionskip}{0pt}
    \setlength{\belowcaptionskip}{4pt}
    \caption{\raggedright{Ablation study of design choices for simulation accuracy.}}
    \label{tab:simulation_accuracy_ablation}
    \centering
    \footnotesize
    \setlength{\tabcolsep}{2pt}
    \renewcommand{\arraystretch}{1.15}
    \begin{tabular*}{\linewidth}{@{\extracolsep{\fill}}lcc@{}}
        \toprule
        Setting & NMSE $\downarrow$ & RDE $\downarrow$ \\
        \midrule
        Full Model & $\text{\bfseries 0.982}\times\text{\bfseries 10}^{-\text{\bfseries 3}}$ & \textbf{2.384\%} \\
        w/o Pos. Enc. & $\text{1.745}\times\text{10}^{-\text{3}}$ & 3.265\% \\
        w/o Smooth Lifting & $\text{3.331}\times\text{10}^{-\text{3}}$ & 4.697\% \\
        w/o Cut-Aware Samp. & $\text{1.880}\times\text{10}^{-\text{3}}$ & 3.430\% \\
        w/o Jump Constr. & $\text{1.729}\times\text{10}^{-\text{3}}$ & 3.369\% \\
        \bottomrule
    \end{tabular*}
\end{minipage}
\end{table}

\noindent\textbf{Cross-Cut Separation.}
We evaluate cross-cut separation using two complementary metrics. Cross-Side Similarity
(CSS) measures the mean squared cosine similarity of skinning weight vectors
over all pairs of positive- and negative-lift samples.
Opposite-Lift Similarity (OLS)
measures the squared cosine similarity of skinning weight vectors at the same
spatial coordinate $\refX$ with lifting coordinate values $+1$ and $-1$.
Lower CSS indicates greater cross-cut separation, while lower OLS indicates
distinct skinning weights for opposite lifting coordinate values at the same
spatial location. Tab.~\ref{tab:discontinuity_ablation} shows that the full model
achieves the lowest CSS and OLS, supporting each design choice.

\noindent\textbf{Simulation Accuracy.}
To assess the contribution of each design choice to simulation accuracy,
we use the same evaluation settings as in Tab.~\ref{tab:simulation_accuracy}.
Tab.~\ref{tab:simulation_accuracy_ablation} shows that the full model achieves
the lowest NMSE and RDE, supporting the effectiveness of each component.
\par

\vspace{-0.4em}
\section{Conclusion}
\vspace{-0.3em}
In this paper, we present NeuralCut, a data-free learning framework that adopts
a neural skinning-based reduced-order formulation for real-time cut simulation
of deformable 3D objects. NeuralCut
employs a geometry-derived lifting-and-restriction formulation to construct
cut-conditioned neural skinning fields, which are learned through
physics-informed self-supervision using cut-aware importance sampling and a cross-side
jump constraint. Experiments demonstrate real-time reduced-order cut
simulation across varying 3D objects and cut configurations, with objects
represented as meshes or Gaussian splats. We further demonstrate the application
of our method to robot interaction simulation and cross-object generalization
of cut-conditioned skinning using a transformer-based model.

\noindent\textbf{Limitation and Future Work.}
As a reduced-order simulation framework, NeuralCut may offer lower physical
precision compared to traditional high-fidelity full-space simulations when
dealing with extremely complex deformations. One possible approach to addressing
this limitation is to augment the reduced representation with a complementary
neural deformation model. Another extension is to integrate NeuralCut with
reinforcement learning to train control policies for robotic cutting tasks.
We leave these extensions as future work.
\par

\clearpage
\section*{AI Use Statement}
AI tools were used to improve the clarity and readability of the manuscript and assist with literature search. The authors take full responsibility for the final work.

\section*{Ethics Statement}
Our study focuses on physics-based simulation of deformable-object cutting.
All experimental evaluations are conducted using synthetic, publicly available,
or self-captured datasets, curated to avoid sensitive or private content. We
assert that this research has been carried out in accordance with the code of
ethics.

\section*{Reproducibility Statement}
In order to support reproducibility and verification, we present implementation
and evaluation details in our paper, and will release the associated source
code upon acceptance.

\setlength{\bibsep}{4pt plus .3pt minus .3pt}
\bibliography{iclr2027_conference}

@String(CVPR  = {Proceedings of the IEEE/CVF Conference on Computer Vision and Pattern Recognition})

@String(ECCV  = {Proceedings of the European Conference on Computer Vision})

@String(NIPS  = {Advances in Neural Information Processing Systems})

@String(ICLR  = {International Conference on Learning Representations})

@String(ICRA  = {Proceedings of the IEEE International Conference on Robotics and Automation})

@String(TOG   = {ACM Transactions on Graphics})

@String(CGF   = {Computer Graphics Forum})

@String(SIGA  = {ACM SIGGRAPH Asia Conference Proceedings})

@String(SIG   = {ACM SIGGRAPH Conference Proceedings})

@inproceedings{lei2026physskin,
  title     = {{{PhysSkin}: Real-Time and Generalizable Physics-Based Animation via Self-Supervised Neural Skinning}},
  author    = {Lei, Yuanhang and Cheng, Tao and Li, Xingxuan and Zhao, Boming and Huang, Siyuan and Hu, Ruizhen and Chen, Peter Yichen and Bao, Hujun and Cui, Zhaopeng},
  booktitle = CVPR,
  year      = {2026}
}

@article{zhao2023michelangelo,
  title   = {{{Michelangelo}: Conditional {3D} Shape Generation Based on Shape-Image-Text Aligned Latent Representation}},
  author  = {Zhao, Zibo and Liu, Wen and Chen, Xin and Zeng, Xianfang and Wang, Rui and Cheng, Pei and Fu, Bin and Chen, Tao and Yu, Gang and Gao, Shenghua},
  journal = NIPS,
  volume  = {36},
  pages   = {73969--73982},
  year    = {2023}
}

@article{zhang20233dshape2vecset,
  title     = {{{3DShape2VecSet}: A {3D} Shape Representation for Neural Fields and Generative Diffusion Models}},
  author    = {Zhang, Biao and Tang, Jiapeng and Niessner, Matthias and Wonka, Peter},
  journal   = TOG,
  volume    = {42},
  number    = {4},
  pages     = {1--16},
  year      = {2023},
  publisher = {ACM New York, NY, USA}
}

@inproceedings{chang2025windlifter,
  title        = {{Lifting the Winding Number: Precise Discontinuities in
                  Neural Fields for Physics Simulation}},
  author       = {Chang, Yue and Liu, Mengfei and Wang, Zhecheng and
                  Chen, Peter Yichen and Grinspun, Eitan},
  booktitle    = SIG,
  year         = {2025},
  doi          = {10.1145/3721238.3730597}
}

@inproceedings{liu2025discontgrad,
  title        = {{Precise Gradient Discontinuities in Neural Fields for
                  Subspace Physics}},
  author       = {Liu, Mengfei and Chang, Yue and Wang, Zhecheng and
                  Chen, Peter Yichen and Grinspun, Eitan},
  booktitle    = SIGA,
  year         = {2025},
  doi          = {10.1145/3757377.3763810}
}

@article{barbivc2005real,
  title={{Real-time subspace integration for {St. Venant-Kirchhoff} deformable models}},
  author={Barbi{\v{c}}, Jernej and James, Doug L},
  journal=TOG,
  volume={24},
  number={3},
  pages={982--990},
  year={2005},
  publisher={ACM New York, NY, USA}
}

@inproceedings{fulton2019latent,
  title={{Latent-space dynamics for reduced deformable simulation}},
  author={Fulton, Lawson and Modi, Vismay and Duvenaud, David and Levin, David IW and Jacobson, Alec},
  booktitle=CGF,
  volume={38},
  pages={379--391},
  year={2019},
  organization={Wiley Online Library}
}

@article{shen2021high,
  title={{High-order differentiable autoencoder for nonlinear model reduction}},
  author={Shen, Siyuan and Yang, Yin and Shao, Tianjia and Wang, He and Jiang, Chenfanfu and Lan, Lei and Zhou, Kun},
  journal=TOG,
  year={2021}
}

@inproceedings{zong2023neural,
  title={{Neural stress fields for reduced-order elastoplasticity and fracture}},
  author={Zong, Zeshun and Li, Xuan and Li, Minchen and Chiaramonte, Maurizio M and Matusik, Wojciech and Grinspun, Eitan and Carlberg, Kevin and Jiang, Chenfanfu and Chen, Peter Yichen},
  booktitle=SIGA,
  pages={1--11},
  year={2023}
}

@inproceedings{sharp2023data,
  title={{Data-free learning of reduced-order kinematics}},
  author={Sharp, Nicholas and Romero, Cristian and Jacobson, Alec and Vouga, Etienne and Kry, Paul and Levin, David IW and Solomon, Justin},
  booktitle=SIG,
  pages={1--9},
  year={2023}
}

@article{lyu2024accelerate,
  title={{Accelerate Neural Subspace-Based Reduced-Order Solver of Deformable Simulation by {Lipschitz} Optimization}},
  author={Lyu, Aoran and Zhao, Shixian and Xian, Chuhua and Cen, Zhihao and Cai, Hongmin and Fang, Guoxin},
  journal=TOG,
  volume={43},
  number={6},
  pages={1--10},
  year={2024},
  publisher={ACM New York, NY, USA}
}

@inproceedings{wang2024neural,
  title={{Neural Modes: Self-supervised Learning of Nonlinear Modal Subspaces}},
  author={Wang, Jiahong and Du, Yinwei and Coros, Stelian and Thomaszewski, Bernhard},
  booktitle=CVPR,
  pages={23158--23167},
  year={2024}
}

@article{chang2025shape,
  title={{Shape Space Spectra}},
  author={Chang, Yue and Benchekroun, Otman and Chiaramonte, Maurizio M and Chen, Peter Yichen and Grinspun, Eitan},
  journal=TOG,
  year={2025}
}

@incollection{sifakis2012fem,
  title={{{FEM} simulation of {3D} deformable solids: a practitioner's guide to theory, discretization and model reduction}},
  author={Sifakis, Eftychios and Barbic, Jernej},
  booktitle={ACM SIGGRAPH 2012 Courses},
  publisher={ACM},
  pages={1--50},
  year={2012}
}

@article{chen2023crom,
  title={{{CROM}: Continuous reduced-order modeling of {PDEs} using implicit neural representations}},
  author={Chen, Peter Yichen and Xiang, Jinxu and Cho, Dong Heon and Chang, Yue and Pershing, GA and Maia, Henrique Teles and Chiaramonte, Maurizio M and Carlberg, Kevin and Grinspun, Eitan},
  journal=ICLR,
  year={2023}
}

@inproceedings{chang2023licrom,
  title={{{LiCROM}: Linear-subspace continuous reduced order modeling with neural fields}},
  author={Chang, Yue and Chen, Peter Yichen and Wang, Zhecheng and Chiaramonte, Maurizio M and Carlberg, Kevin and Grinspun, Eitan},
  booktitle=SIGA,
  pages={1--12},
  year={2023}
}

@article{modi2024simplicits,
  title={{{Simplicits}: Mesh-free, geometry-agnostic elastic simulation}},
  author={Modi, Vismay and Sharp, Nicholas and Perel, Or and Sueda, Shinjiro and Levin, David IW},
  journal=TOG,
  volume={43},
  number={4},
  pages={1--11},
  year={2024},
  publisher={ACM New York, NY, USA}
}

@article{benchekroun2023fast,
  title={{Fast Complementary Dynamics via Skinning Eigenmodes}},
  author={Benchekroun, Otman and Zhang, Jiayi Eris and Chaudhuri, Siddhartha and Grinspun, Eitan and Zhou, Yi and Jacobson, Alec},
  journal=TOG,
  year={2023}
}

@article{liu2025config,
  title={{{ConFIG}: Towards conflict-free training of physics informed neural networks}},
  author={Liu, Qiang and Chu, Mengyu and Thuerey, Nils},
  journal=ICLR,
  year={2025}
}

@inproceedings{liao2026boundary,
  title={{Boundary-aware Neural Model Reduction for {PDEs}}},
  author={Liao, Li and Shen, Pengfei and Peng, Yifan},
  booktitle=SIG,
  pages={1--11},
  year={2026}
}

@article{chen2023crommpm,
  title={{Model Reduction for the Material Point Method via an Implicit Neural Representation of the Deformation Map}},
  author={Chen, Peter Yichen and Chiaramonte, Maurizio M. and Grinspun, Eitan and Carlberg, Kevin},
  journal={Journal of Computational Physics},
  volume={478},
  pages={111908},
  year={2023},
  doi={10.1016/j.jcp.2023.111908}
}

@inproceedings{feng2024nah,
  title={{Neural-Assisted Homogenization of Yarn-Level Cloth}},
  author={Feng, Xudong and Wang, Huamin and Yang, Yin and Xu, Weiwei},
  booktitle=SIG,
  year={2024}
}

@inproceedings{kim2019deep,
  title={{Deep Fluids: A Generative Network for Parameterized Fluid Simulations}},
  author={Kim, Byungsoo and Azevedo, Vinicius C. and Thuerey, Nils and Kim, Theodore and Gross, Markus and Solenthaler, Barbara},
  booktitle=CGF,
  volume={38},
  pages={59--70},
  year={2019}
}

@article{chu2022physics,
  title={{Physics Informed Neural Fields for Smoke Reconstruction with Sparse Data}},
  author={Chu, Mengyu and Liu, Lingjie and Zheng, Quan and Franz, Erik and Seidel, Hans-Peter and Theobalt, Christian and Zayer, Rhaleb},
  journal=TOG,
  volume={41},
  number={4},
  pages={119:1--119:14},
  year={2022}
}

@article{deng2023neural,
  title={{Fluid Simulation on Neural Flow Maps}},
  author={Deng, Yitong and Yu, Hong-Xing and Zhang, Diyang and Wu, Jiajun and Zhu, Bo},
  journal=TOG,
  volume={42},
  number={6},
  pages={244:1--244:21},
  year={2023}
}

@inproceedings{wang2024pict,
  title={{Physics-Informed Learning of Characteristic Trajectories for Smoke Reconstruction}},
  author={Wang, Yiming and Tang, Siyu and Chu, Mengyu},
  booktitle=SIG,
  year={2024},
  doi={10.1145/3641519.3657483}
}

@inproceedings{jain2024neural,
  title={{Neural {Monte Carlo} Fluid Simulation}},
  author={Jain, Pranav and Qu, Ziyin and Chen, Peter Yichen and Stein, Oded},
  booktitle=SIG,
  year={2024},
  doi={10.1145/3641519.3657438}
}

@inproceedings{tao2024neural,
  title={{Neural Implicit Reduced Fluid Simulation}},
  author={Tao, Yuanyuan and Puhachov, Ivan and Nowrouzezahrai, Derek and Kry, Paul},
  booktitle=SIGA,
  pages={1--11},
  year={2024}
}

@article{romero2021contact,
  title={{Learning Contact Corrections for Handle-Based Subspace Dynamics}},
  author={Romero, Cristian and Casas, Dan and P{\'e}rez, Jes{\'u}s and Otaduy, Miguel},
  journal=TOG,
  volume={40},
  number={4},
  year={2021},
  doi={10.1145/3450626.3459875}
}

@inproceedings{yang2020learning,
  title={{Learning Physical Constraints with Neural Projections}},
  author={Yang, Shuqi and He, Xingzhe and Zhu, Bo},
  booktitle=NIPS,
  year={2020}
}

@inproceedings{cai2022csdf,
  title={{Active Learning Neural {C-Space} Signed Distance Fields for Reduced Deformable Self-Collision}},
  author={Cai, Xinhao and Coevoet, Eulalie and Jacobson, Alec and Kry, Paul},
  booktitle={Proceedings of Graphics Interface 2022},
  pages={92--100},
  year={2022},
  doi={10.20380/GI2022.11}
}

@inproceedings{holden2019subspace,
  title={{Subspace Neural Physics: Fast Data-Driven Interactive Simulation}},
  author={Holden, Daniel and Duong, Bang Chi and Datta, Sayantan and Nowrouzezahrai, Derek},
  booktitle={ACM SIGGRAPH/Eurographics Symposium on Computer Animation},
  year={2019},
  doi={10.1145/3309486.3340245}
}

@article{bertiche2022ncs,
  title={{Neural Cloth Simulation}},
  author={Bertiche, Hugo and Madadi, Meysam and Escalera, Sergio},
  journal=TOG,
  volume={41},
  number={6},
  year={2022},
  doi={10.1145/3550454.3555491}
}

@inproceedings{kair2024neuralclothsim,
  title={{{NeuralClothSim}: Neural Deformation Fields Meet the Thin Shell Theory}},
  author={Kairanda, Navami and Habermann, Marc and Theobalt, Christian and Golyanik, Vladislav},
  booktitle=NIPS,
  year={2024}
}

@inproceedings{zhang2024ngdsr,
  title={{Neural Garment Dynamic Super-Resolution}},
  author={Zhang, Meng and Li, Jun},
  booktitle=SIGA,
  year={2024},
  doi={10.1145/3680528.3687610}
}

@inproceedings{Bielser:2000:ISSC,
  title={{Interactive Simulation of Surgical Cuts}},
  author={Bielser, Daniel and Gross, Markus H.},
  booktitle={Proceedings of the 8th Pacific Conference on Computer Graphics and Applications},
  year={2000}
}

@inproceedings{Mor:2000:MSTM,
  title={{Modifying Soft Tissue Models: Progressive Cutting with Minimal New Element Creation}},
  author={Mor, Andrew B. and Kanade, Takeo},
  booktitle={Proceedings of the Third International Conference on Medical Image Computing and Computer-Assisted Intervention},
  pages={598--607},
  year={2000}
}

@article{Busaryev:2013:AFS,
  title={{Adaptive Fracture Simulation of Multi-Layered Thin Plates}},
  author={Busaryev, Oleksiy and Dey, Tamal K. and Wang, Huamin},
  journal=TOG,
  volume={32},
  number={4},
  pages={52:1--52:6},
  year={2013},
  doi={10.1145/2461912.2461920}
}

@article{Chen:2014:refine,
  title={{Physics-Inspired Adaptive Fracture Refinement}},
  author={Chen, Zhili and Yao, Miaojun and Feng, Renguo and Wang, Huamin},
  journal=TOG,
  volume={33},
  number={4},
  pages={113:1--113:7},
  year={2014},
  doi={10.1145/2601097.2601115}
}

@incollection{jiang2016material,
  title={{The Material Point Method for Simulating Continuum Materials}},
  author={Jiang, Chenfanfu and Schroeder, Craig and Teran, Joseph and Stomakhin, Alexey and Selle, Andrew},
  booktitle={ACM SIGGRAPH 2016 Courses},
  pages={1--52},
  year={2016},
  publisher={ACM}
}

@article{su2022ulmpm,
  title={{{A-ULMPM}: An Adaptively Updated {Lagrangian} Material Point Method for Efficient Physics Simulation without Numerical Fracture}},
  author={Su, Haozhe and Xue, Tao and Han, Chengguizi and Aanjaneya, Mridul},
  journal=CGF,
  volume={41},
  number={2},
  pages={325--341},
  year={2022}
}

@article{fan2025hybrid,
  title={{A Hybrid {Lagrangian}--{Eulerian} Formulation of Thin-Shell Fracture}},
  author={Fan, L. and Chitalu, F. M. and Komura, T.},
  journal=CGF,
  pages={e15273},
  year={2025}
}

@article{Moes:1999:XFEM,
  title={{A Finite Element Method for Crack Growth without Remeshing}},
  author={Mo{\"e}s, Nicolas and Dolbow, John and Belytschko, Ted},
  journal={International Journal for Numerical Methods in Engineering},
  volume={46},
  number={1},
  pages={131--150},
  year={1999}
}

@article{Kaufmann:2019:enrich,
  title={{Enrichment Textures for Detailed Cutting of Shells}},
  author={Kaufmann, Peter and Martin, Sebastian and Botsch, Mario and Grinspun, Eitan and Gross, Markus},
  journal=TOG,
  volume={28},
  number={3},
  pages={50:1--50:10},
  year={2009},
  doi={10.1145/1531326.1531356}
}

@article{Koschier:2017:RobustXFEM,
  title={{Robust {eXtended} Finite Elements for Complex Cutting of Deformables}},
  author={Koschier, Dan and Bender, Jan and Thuerey, Nils},
  journal=TOG,
  volume={36},
  number={4},
  pages={55:1--55:13},
  year={2017},
  doi={10.1145/3072959.3073666}
}

@article{xfemCutting2024,
  title={{Generalized {eXtended} Finite Element Method for Deformable Cutting via Boolean Operations}},
  author={Ton-That, Quoc-Minh and Kry, Paul G. and Andrews, Sheldon},
  journal=CGF,
  volume={43},
  number={8},
  year={2024}
}

@article{Wu:2015:CutSurvey,
  title={{A Survey of Physically Based Simulation of Cuts in Deformable Bodies}},
  author={Wu, Jun and Westermann, R{\"u}diger and Dick, Christian},
  journal=CGF,
  volume={34},
  number={6},
  pages={161--187},
  year={2015},
  doi={10.1111/cgf.12528}
}

@inproceedings{Bielser:2003:StateMachine,
  title={{A State Machine for Real-Time Cutting of Tetrahedral Meshes}},
  author={Bielser, Daniel and Glardon, Pascal and Teschner, Matthias and Gross, Markus},
  booktitle={11th Pacific Conference on Computer Graphics and Applications},
  pages={377--386},
  year={2003}
}

@article{Paulus:2015:VirtualCutting,
  title={{Virtual Cutting of Deformable Objects Based on Efficient Topological Operations}},
  author={Paulus, Christoph J. and Untereiner, Lionel and Courtecuisse, Hadrien and Cotin, St{\'e}phane and Cazier, David},
  journal={The Visual Computer},
  volume={31},
  number={6--8},
  pages={831--841},
  year={2015},
  doi={10.1007/s00371-015-1123-x}
}

@article{Areias:2017:SteinerCutting,
  title={{{Steiner}-Point Free Edge Cutting of Tetrahedral Meshes with Applications in Fracture}},
  author={Areias, P. and Rabczuk, Timon},
  journal={Finite Elements in Analysis and Design},
  volume={132},
  pages={27--41},
  year={2017},
  doi={10.1016/j.finel.2017.05.001}
}

@article{Molino:2004:VNA,
  title={{A Virtual Node Algorithm for Changing Mesh Topology During Simulation}},
  author={Molino, Neil and Bao, Zhaosheng and Fedkiw, Ronald},
  journal=TOG,
  volume={23},
  number={3},
  pages={385--392},
  year={2004},
  doi={10.1145/1015706.1015734}
}

@inproceedings{Sifakis:2007:ArbitraryCutting,
  title={{Arbitrary Cutting of Deformable Tetrahedralized Objects}},
  author={Sifakis, Eftychios and Der, Kevin G. and Fedkiw, Ronald},
  booktitle={ACM SIGGRAPH/Eurographics Symposium on Computer Animation},
  pages={73--80},
  year={2007},
  doi={10.2312/SCA/SCA07/073-080}
}

@article{Jerabkova:2009:XFEMCutting,
  title={{Stable Cutting of Deformable Objects in Virtual Environments Using {XFEM}}},
  author={Je\v{r}{\'a}bkov\'a, Lenka and Kuhlen, Torsten},
  journal={IEEE Computer Graphics and Applications},
  volume={29},
  number={2},
  pages={61--71},
  year={2009},
  doi={10.1109/MCG.2009.32}
}

@inproceedings{Jamdagni:2019:RoboticCutting,
  title={{Robotic Cutting of Solids Based on Fracture Mechanics and {FEM}}},
  author={Jamdagni, Prajjwal and Jia, Yan-Bin},
  booktitle={IEEE/RSJ International Conference on Intelligent Robots and Systems},
  pages={8246--8251},
  year={2019},
  doi={10.1109/IROS40897.2019.8967988}
}

@inproceedings{heiden2021disect,
  author={Heiden, Eric and Macklin, Miles and Narang, Yashraj S. and Fox, Dieter and Garg, Animesh and Ramos, Fabio},
  title={{{DiSECt}: A Differentiable Simulation Engine for Autonomous Robotic Cutting}},
  booktitle={Proceedings of Robotics: Science and Systems},
  year={2021},
  address={Virtual},
  month={July},
  doi={10.15607/RSS.2021.XVII.067}
}

@inproceedings{beltran2024sliceit,
  title        = {{{SliceIt!} -- A Dual Simulator Framework for Learning Robot Food Slicing}},
  author       = {Beltran-Hernandez, Cristian C. and Erbetti, Nicolas and Hamaya, Masashi},
  booktitle    = ICRA,
  pages        = {4296--4302},
  year         = {2024},
  organization = {IEEE},
  doi          = {10.1109/ICRA57147.2024.10611596}
}

@article{xu2020rignet,
  title={{{RigNet}: Neural rigging for articulated characters}},
  author={Xu, Zhan and Zhou, Yang and Kalogerakis, Evangelos and Landreth, Chris and Singh, Karan},
  journal=TOG,
  year={2020}
}

@misc{sketchfab2026,
  author={{Sketchfab}},
  title={{{Sketchfab}: The Leading Platform for {3D} \& {AR} on the Web}},
  howpublished={Available at \href{https://sketchfab.com/}{sketchfab.com}},
  year={2026}
}

@article{chang2015shapenet,
  title={{{ShapeNet}: An information-rich {3D} model repository}},
  author={Chang, Angel X and Funkhouser, Thomas and Guibas, Leonidas and Hanrahan, Pat and Huang, Qixing and Li, Zimo and Savarese, Silvio and Savva, Manolis and Song, Shuran and Su, Hao and others},
  journal={arXiv preprint arXiv:1512.03012},
  year={2015}
}

@article{chen2025robotwin,
  title={{{RoboTwin} 2.0: A Scalable Data Generator and Benchmark with Strong Domain Randomization for Robust Bimanual Robotic Manipulation}},
  author={Chen, Tianxing and Chen, Zanxin and Chen, Baijun and Cai, Zijian and Liu, Yibin and Li, Zixuan and Liang, Qiwei and Lin, Xianliang and Ge, Yiheng and Gu, Zhenyu and others},
  journal={arXiv preprint arXiv:2506.18088},
  year={2025}
}

@article{kerbl20233dgs,
  title={{{3D} Gaussian Splatting for Real-Time Radiance Field Rendering}},
  author={Kerbl, Bernhard and Kopanas, Georgios and Leimk{\"u}hler, Thomas and Drettakis, George},
  journal=TOG,
  volume={42},
  number={4},
  pages={139:1--139:14},
  year={2023},
  doi={10.1145/3592433}
}

@inproceedings{yang2026megas,
  title={{{MeGAS}: Thermomechanical Dynamic Gaussian Splatting for Thermophysical Scene Editing}},
  author={Yang, Zesong and Lei, Yuanhang and Cui, Liyuan and Chen, Yihang and Huang, Jiaer and Zhao, Boming and Chen, Peter Yichen and Bao, Hujun and Cui, Zhaopeng},
  booktitle=ECCV,
  pages={390--409},
  year={2026}
}

@inproceedings{feng2024evsplitting,
  title={{{EVSplitting}: An Efficient and Visually Consistent Splitting Algorithm for {3D} Gaussian Splatting}},
  author={Feng, Qi-Yuan and Cao, Geng-Chen and Chen, Hao-Xiang and Xu, Qun-Ce and Mu, Tai-Jiang and Martin, Ralph and Hu, Shi-Min},
  booktitle=SIGA,
  pages={1--11},
  year={2024},
  doi={10.1145/3680528.3687592}
}

@article{huang2018robust,
  title={{Robust Watertight Manifold Surface Generation Method for {ShapeNet} Models}},
  author={Huang, Jingwei and Su, Hao and Guibas, Leonidas},
  journal={arXiv preprint arXiv:1802.01698},
  year={2018}
}

@article{huang2020manifoldplus,
  title={{{ManifoldPlus}: A Robust and Scalable Watertight Manifold Surface Generation Method for Triangle Soups}},
  author={Huang, Jingwei and Zhou, Yichao and Guibas, Leonidas},
  journal={arXiv preprint arXiv:2005.11621},
  year={2020}
}

@inproceedings{chen2025dora,
  title={{Dora: Sampling and Benchmarking for {3D} Shape Variational Auto-Encoders}},
  author={Chen, Rui and Zhang, Jianfeng and Liang, Yixun and Luo, Guan and Li, Weiyu and Liu, Jiarui and Li, Xiu and Long, Xiaoxiao and Feng, Jiashi and Tan, Ping},
  booktitle=CVPR,
  pages={16251--16261},
  year={2025}
}

@article{3dgrt2024,
  title={{{3D} Gaussian Ray Tracing: Fast Tracing of Particle Scenes}},
  author={Moenne-Loccoz, Nicolas and Mirzaei, Ashkan and Perel, Or and de Lutio, Riccardo and Martinez Esturo, Janick and State, Gavriel and Fidler, Sanja and Sharp, Nicholas and Gojcic, Zan},
  journal=TOG,
  year={2024}
}

@inproceedings{koh2026culinarycut,
  title={{{CulinaryCut}: A Physics-aware Vision-Language-Action Benchmark for Food Cutting via Material Point Method}},
  author={Koh, Hyunseo and Song, Chang-Yong and Choi, Youngjae and Viveiros, Misa and Hyde, David and Kim, Heewon},
  booktitle=ECCV,
  year={2026},
}

@article{hu2020fast,
  title={{Fast tetrahedral meshing in the wild}},
  author={Hu, Yixin and Schneider, Teseo and Wang, Bolun and Zorin, Denis and Panozzo, Daniele},
  journal=TOG,
  year={2020}
}

@book{li2026physics,
  title     = {{Physics-Based Simulation}},
  author    = {Li, Minchen and Jiang, Chenfanfu and Luo, Zhaofeng and Du, Wenxin and Yu, Chang and Kova{\v{c}}i{\v{c}}, {\v{Z}}iga and Xie, Tianyi},
  year      = {2026},
  month     = mar,
  version   = {1.0.3},
  doi       = {10.5281/zenodo.20597655},
  url       = {https://doi.org/10.5281/zenodo.20597655},
  publisher = {Open Source Online Book},
  note      = {Live version available at \url{https://phys-sim-book.github.io/}}
}

@book{nocedal2006numerical,
  title={{Numerical optimization}},
  author={Nocedal, Jorge and Wright, Stephen J},
  year={2006},
  publisher={Springer}
}

@misc{polyscope,
  title = {{Polyscope}},
  author = {Nicholas Sharp and others},
  year = {2019},
  note = {\url{https://www.polyscope.run}}
}

@InProceedings{Xiang_2026_CVPR,
    author={Xiang, Donglai and Modi, Vismay and Dagli, Rishit and Trusty, Ty and Daviet, Gilles and Chen, Anka He and Sharp, Nicholas and Levin, David I.W.},
    title={{{FreeForm}: Reduced-Order Deformable Simulation from Particle-Based Skinning Eigenmodes}},
    booktitle=CVPR,
    month={June},
    year={2026},
    pages={32475-32484}
}

@inproceedings{guo2026tactile,
  title     = {{Reduced-order Neural Modeling with Differentiable Simulation for High-Detail Tactile Perception}},
  author    = {Guo, Yuhu and Shen, Zhikai and Qu, Jiasheng and Qian, Chenghao and Huang, Yuming and Chen, Bin and Fang, Guoxing},
  booktitle = {2026 IEEE 9th International Conference on Soft Robotics (RoboSoft)},
  publisher = {IEEE},
  year      = {2026}
}

@inproceedings{cen2026realsimloop,
  title     = {{{RealSimLoop}: Online Real-to-Sim Adaptation via Differentiable Reduced-Order Simulation with Vision Feedback}},
  author    = {Cen, Zhihao and Xian, Chuhua and Sun, Hailin and Liufu, Yuliang and Zhang, Zhen and Chu, Xiangyu and Cai, Hongmin and Zhang, Yunbo and Fang, Guoxin},
  booktitle = {Proceedings of the 2026 ACM SIGGRAPH Asia Conference},
  publisher = {Association for Computing Machinery},
  year      = {2026},
  doi       = {10.1145/3829340.3842376}
}

@misc{macklin2022warp,
  title  = {{Warp}: A High-performance {Python} Framework for {GPU} Simulation and Graphics},
  author = {Macklin, Miles},
  year   = {2022},
  month  = mar,
  note   = {NVIDIA GPU Technology Conference (GTC)},
  url    = {https://github.com/NVIDIA/warp}
}

@inproceedings{lei2026diffwind,
  title = {{DiffWind: Physics-Informed Differentiable Modeling of Wind-Driven Object Dynamics}},
  author = {Lei, Yuanhang and Zhao, Boming and Yang, Zesong and Li, Xingxuan and Cheng, Tao and Peng, Haocheng and Zhang, Ru and Yang, Yang and Huang, Siyuan and Shen, Yujun and Hu, Ruizhen and Bao, Hujun and Cui, Zhaopeng},
  booktitle = ICLR,
  pages = {23469--23494},
  year = {2026}
}

@article{lei2026physskinplus,
  title = {{PhysSkin++: Generalizable Self-Supervised Neural Skinning for Real-Time Interactive Physics-Based Animation}},
  author = {Lei, Yuanhang and Liu, Baofei and Li, Xingxuan and Cheng, Tao and Wang, Zixuan and Zhao, Boming and Shen, Yujun and Huang, Siyuan and Hu, Ruizhen and Chen, Peter Yichen and Bao, Hujun and Cui, Zhaopeng},
  journal = {arXiv preprint arXiv:2610.26067},
  year = {2026}
}

@article{cheng2026posespecgs,
  title = {{PoseSpecGS: Pose-Aligned Multimodal Gaussian Splatting with Spectrum-Response Rendering}},
  author = {Cheng, Tao and Li, Xingxuan and Lei, Yuanhang and Shi, Weiran and Feng, Minghao and Yang, Zesong and Bao, Hujun and Cui, Zhaopeng},
  journal = {arXiv preprint arXiv:2612.22300},
  year = {2026}
}

@misc{lei2026physstudio,
  title = {{PhysStudio: An Open-Source World Simulator for Physics-Based Animation}},
  author = {Lei, Yuanhang and Yang, Zesong and Liu, Baofei and Wang, Zixuan and Feng, Minghao and Cheng, Tao and Li, Xingxuan and Shi, Weiran and Hu, Ruizhen and Chen, Peter Yichen and Huang, Siyuan and Bao, Hujun and Cui, Zhaopeng},
  howpublished = {GitHub repository},
  year = {2026},
  url = {https://github.com/zju3dv/PhysStudio}
}
\bibliographystyle{iclr2027_conference}

\clearpage
\setlength{\abovecaptionskip}{\mainOriginalAboveCaptionSkip}
\setlength{\belowcaptionskip}{\mainOriginalBelowCaptionSkip}
\setlength{\textfloatsep}{\mainOriginalTextFloatSep}
\setlength{\intextsep}{\mainOriginalInTextSep}
\setlength{\floatsep}{\mainOriginalFloatSep}
\setlength{\abovedisplayskip}{\mainOriginalAboveDisplaySkip}
\setlength{\belowdisplayskip}{\mainOriginalBelowDisplaySkip}
\setlength{\abovedisplayshortskip}{\mainOriginalAboveDisplayShortSkip}
\setlength{\belowdisplayshortskip}{\mainOriginalBelowDisplayShortSkip}
\appendix
\section*{Appendix}
\section{Background}
\label{app:background}

\subsection{Continuum Mechanics}
\label{app:continuum_mechanics}

NeuralCut follows the standard continuum-mechanics formulation for deformable
3D objects~\citep{sifakis2012fem}. For the deformation map
$\defX=\DeformationMap_{\Gamma}(\refX,\dofs)$ introduced in
Eq.~(\plaineqref{eq:skinning_map}), the deformation gradient and its Jacobian
determinant are:
\begin{equation}
    F_{\Gamma}(\refX,\dofs)
    =
    \frac{\partial\DeformationMap_{\Gamma}(\refX,\dofs)}{\partial\refX},
    \qquad
    J_{\Gamma}(\refX,\dofs)=\det F_{\Gamma}(\refX,\dofs).
    \label{eq:appendix_deformation_gradient}
\end{equation}
A hyperelastic constitutive model assigns the strain-energy density
$\MaterialEnergy(F_{\Gamma})$ to each material point. The corresponding
elastic potential energy is obtained by integrating this density over the
reference domain $\Domain$, as used in Eqs.~(\plaineqref{eq:reduced_step})
and~(\plaineqref{eq:potential_loss}).

\noindent\textbf{Linear Elasticity.}
For small deformations, the linear strain tensor and strain-energy density are:
\begin{equation}
    \begin{aligned}
        \bm{\varepsilon}(F)
        &={}
        \frac{1}{2}(F^{\top}+F)-\mathbf{I}_{3}, \\
        \MaterialEnergy_{\mathrm{lin}}(F)
        &={}
        \mu_{\mathrm{mat}}\,
        \bm{\varepsilon}(F):\bm{\varepsilon}(F)
        +
        \frac{\lambda_{\mathrm{mat}}}{2}
        \operatorname{tr}\!\left(\bm{\varepsilon}(F)\right)^{2}.
    \end{aligned}
    \label{eq:appendix_linear_elasticity}
\end{equation}
Here, $:$ denotes double contraction. The Lam\'e coefficients are determined
by Young's modulus $Y$ and Poisson's ratio $\nu$ as:
\begin{equation}
    \mu_{\mathrm{mat}}=\frac{Y}{2(1+\nu)},
    \qquad
    \lambda_{\mathrm{mat}}=\frac{Y\nu}{(1+\nu)(1-2\nu)}.
    \label{eq:appendix_lame_parameters}
\end{equation}

\noindent\textbf{Neo-Hookean Elasticity.}
To model large deformations, we use the compressible Neo-Hookean energy:
\begin{equation}
    \MaterialEnergy_{\mathrm{NH}}(F)
    =
    \frac{\mu_{\mathrm{mat}}}{2}
    \left(\operatorname{tr}(F^{\top}F)-3\right)
    -\mu_{\mathrm{mat}}\log J
    +\frac{\lambda_{\mathrm{mat}}}{2}(\log J)^{2},
    \qquad J=\det F,
    \label{eq:appendix_neo_hookean}
\end{equation}
The corresponding first Piola--Kirchhoff stress is:
\begin{equation}
    \mathbf{P}(F)
    =
    \frac{\partial\MaterialEnergy_{\mathrm{NH}}}{\partial F}
    =
    \mu_{\mathrm{mat}}(F-F^{-\top})
    +
    \lambda_{\mathrm{mat}}\log(J)F^{-\top}.
    \label{eq:appendix_neo_hookean_stress}
\end{equation}

\noindent\textbf{Progressive Constitutive Interpolation.}
Following Simplicits~\citep{modi2024simplicits}, we stabilize the early stages of
physics-informed training by progressively interpolating between the two
constitutive models:
\begin{equation}
    \MaterialEnergy_{\tau}(F)
    =
    (1-\alpha_{\tau})\MaterialEnergy_{\mathrm{lin}}(F)
    +
    \alpha_{\tau}\MaterialEnergy_{\mathrm{NH}}(F),
    \qquad \alpha_{\tau}\in[0,1],
    \label{eq:appendix_progressive_material}
\end{equation}
where $\tau$ denotes the training iteration and $\alpha_{\tau}$ increases
smoothly from zero to one. This continuation begins with the well-conditioned
small-deformation model and gradually introduces the nonlinear material
response used for the final neural skinning fields.

\subsection{Full-Space FEM Implicit Integration}
\label{app:full_space_fem}

We next summarize the full-space implicit integrator underlying the
reduced-order formulation in Sec.~\ref{sec:reduced_simulation}. Let
$\mathbf{x}_{t},\mathbf{v}_{t}\in\R^{3n}$ denote the nodal positions and
velocities of a finite-element discretization at time step $t$. Given the
full-space mass matrix $\mathbf{M}_{\mathrm{full}}$, time-step size $h$,
internal elastic force $\mathbf{f}_{\mathrm{int}}$, and external force
$\mathbf{f}_{\mathrm{ext}}$, backward Euler updates the state according to:
\begin{equation}
    \mathbf{x}_{t+1}=\mathbf{x}_{t}+h\mathbf{v}_{t+1},
    \qquad
    \mathbf{M}_{\mathrm{full}}
    (\mathbf{v}_{t+1}-\mathbf{v}_{t})
    =
    h\left(
        \mathbf{f}_{\mathrm{int}}(\mathbf{x}_{t+1})
        +\mathbf{f}_{\mathrm{ext}}
    \right).
    \label{eq:appendix_backward_euler}
\end{equation}
We define the inertial prediction and internal elastic force as:
\begin{equation}
    \mathbf{y}_{t}
    =
    \mathbf{x}_{t}+h\mathbf{v}_{t}
    +h^{2}\mathbf{M}_{\mathrm{full}}^{-1}\mathbf{f}_{\mathrm{ext}},
    \qquad
    \mathbf{f}_{\mathrm{int}}(\mathbf{x})
    =
    -\nabla\ElasticPotential(\mathbf{x}).
    \label{eq:appendix_inertial_prediction}
\end{equation}
Substitution into the backward Euler update yields the nonlinear equilibrium
condition:
\begin{equation}
    \frac{1}{h^{2}}\mathbf{M}_{\mathrm{full}}
    (\mathbf{x}_{t+1}-\mathbf{y}_{t})
    +
    \nabla\ElasticPotential(\mathbf{x}_{t+1})
    =\mathbf{0}.
    \label{eq:appendix_implicit_equilibrium}
\end{equation}

\noindent\textbf{Incremental Potential.}
Eq.~(\plaineqref{eq:appendix_implicit_equilibrium}) is the stationarity
condition of the incremental potential:
\begin{equation}
    \mathcal{I}_{t}(\mathbf{x})
    =
    \frac{1}{2h^{2}}
    \left\|\mathbf{x}-\mathbf{y}_{t}\right\|_{\mathbf{M}_{\mathrm{full}}}^{2}
    +
    \ElasticPotential(\mathbf{x}),
    \qquad
    \mathbf{x}_{t+1}=\arg\min_{\mathbf{x}}\mathcal{I}_{t}(\mathbf{x}).
    \label{eq:appendix_incremental_potential}
\end{equation}
For finite elements $e\in\mathcal{T}$ with reference volumes $V_{e}$, the
elastic potential is assembled as:
\begin{equation}
    \ElasticPotential(\mathbf{x})
    =
    \sum_{e\in\mathcal{T}}
    V_{e}\MaterialEnergy\!\left(F_{e}(\mathbf{x})\right).
    \label{eq:appendix_fem_elastic_potential}
\end{equation}

\noindent\textbf{Newton Solution.}
At Newton iteration $k$, we linearize the stationarity condition and solve:
\begin{equation}
    \mathbf{H}^{k}\Delta\mathbf{x}^{k}
    =
    -\nabla\mathcal{I}_{t}(\mathbf{x}^{k}),
    \qquad
    \mathbf{x}^{k+1}=\mathbf{x}^{k}+\Delta\mathbf{x}^{k},
    \qquad
    \mathbf{H}^{k}
    =
    \frac{1}{h^{2}}\mathbf{M}_{\mathrm{full}}
    +\nabla^{2}\ElasticPotential(\mathbf{x}^{k}).
    \label{eq:appendix_newton_step}
\end{equation}
The effective stiffness matrix $\mathbf{H}^{k}$ can be regularized to maintain
positive definiteness, while its finite-element sparsity permits efficient
solution of the linearized system. Nevertheless, the optimization dimension
still scales with the full set of nodal coordinates. NeuralCut instead
restricts the deformation to the neural skinning subspace in
Eq.~(\plaineqref{eq:skinning_map}) and advances only the reduced-order
coordinates $\dofs$, yielding the reduced implicit update in
Eq.~(\plaineqref{eq:reduced_step}).

\section{Data Preprocessing}
\label{app:data_preprocessing}

\noindent\textbf{Watertight Mesh Conversion.}
For mesh-based training and evaluation, we first convert each input triangle mesh
into a watertight surface. Surface holes, non-manifold structures, and
inconsistent face orientations can make inside--outside classification
ambiguous and consequently compromise volumetric point sampling. We therefore
adopt the open-source robust watertight manifold generation methods of
\citet{huang2018robust,huang2020manifoldplus} to repair and close
the input geometry. The resulting consistently oriented closed manifold
defines a well-formed interior domain for subsequent geometric queries and
stochastic volumetric cubature.

\noindent\textbf{Surface Point Sampling.}
For experiments that require a surface point cloud, we employ Sharp Edge
Sampling (SES)~\citep{chen2025dora}. In addition to sampling the surface area,
SES allocates samples to geometrically salient edges, improving the coverage
of thin structures and high-curvature features that may be sparsely represented
by area-only sampling. We follow the sampling procedure of
Dora~\citep{chen2025dora} and retain the corresponding surface normals for the
cross-object neural skinning model described in Appendix
\ref{app:cross_object_generalization}.

\noindent\textbf{Volumetric Point Sampling.}
The watertight surface permits reliable ray-based classification of uniformly
sampled candidate points~\citep{3dgrt2024}. We draw candidates uniformly from
the normalized bounding volume $[-1,1]^3$, cast rays against the oriented
surface mesh, and retain the points classified inside the enclosed domain.
This rejection-sampling procedure produces uniformly distributed interior
points without constructing a tetrahedral mesh. The resulting points form the
pre-sampled stochastic cubature set used by the cut-aware Monte Carlo procedure
described in Sec.~\ref{sec:physics_informed_learning}.

\noindent\textbf{Interior Cut-Surface Extraction and Texturing.}
To represent newly exposed interiors, we intersect the prescribed cut surface
$\Gamma$ with an auxiliary tetrahedral mesh of the rest shape used only for
surface extraction. For every crossed tetrahedral edge $(i,j)$, the
rest-space intersection vertex is determined by the edge parameter
$u_{ij}\in[0,1]$, while its two copies are updated by the corresponding
one-sided deformation maps:
\begin{equation}
    \widetilde{\mathbf{X}}_{ij}=(1-u_{ij})\mathbf{X}_{i}+u_{ij}\mathbf{X}_{j},
    \qquad
    \widetilde{\mathbf{x}}_{ij}^{\pm}(t)
    =\DeformationMap_{\Gamma}^{\pm}
    \!\left(\widetilde{\mathbf{X}}_{ij},\dofs_t\right).
    \label{eq:cut_surface_intersection_vertex}
\end{equation}
Here, $\DeformationMap_{\Gamma}^{\pm}$ denotes evaluation on the two
one-sided branches of the cut-conditioned deformation map.
The intersections within each tetrahedron form a triangle or quadrilateral,
which we triangulate and duplicate with opposite winding to obtain two
independently indexed cut sides. The resulting faces are appended to the
surface mesh as $\mathcal{F}_{\mathrm{int}}$, while the original boundary
triangles form $\mathcal{F}_{\mathrm{ext}}$. The added vertices therefore
follow the reduced-order deformation without introducing additional degrees
of freedom. For texturing, we register the
source textured surface to the target rest surface and transfer exterior
appearance through surface projection and barycentric texture sampling. Since
the interior faces have no source-surface correspondence, we assign them a
representative material color $\mathbf{c}_{\mathrm{cut}}$ estimated from the
source texture. All texture coordinates and material assignments are fixed in
the rest configuration and reused throughout the simulation.

\section{Simulation with 3D Gaussian Representations}
\label{app:3dgs_simulation}

This section provides the technical details of coupling NeuralCut with 3D
Gaussian Splatting (3DGS)~\citep{kerbl20233dgs}. We first regularize the
reconstructed Gaussian representation, split the Gaussians intersected by a
prescribed cut, and then evaluate the cut-conditioned neural skinning fields at
the resulting Gaussian centers. The resulting weights bind the Gaussian
representation to the reduced physical state used for simulation.

\subsection{Continuous Gaussian Binding}
\label{app:gaussian_binding}

A 3DGS representation consists of anisotropic Gaussian primitives
$\mathcal{G}=\{\mathcal{G}_{g}\}_{g=1}^{N_{G}}$~\citep{kerbl20233dgs,cheng2026posespecgs}. In the rest configuration,
each primitive is parameterized as:
\begin{equation}
    \mathcal{G}_{g}^{0}
    =
    \left\{
        \bm{\mu}_{g}^{0},
        \mathbf{R}_{g}^{0},
        \bm{s}_{g}^{0},
        \alpha_{g},
        \bm{c}_{g}
    \right\},
    \qquad
    \bm{\Sigma}_{g}^{0}
    =
    \mathbf{R}_{g}^{0}\mathbf{S}_{g}^{0}
    (\mathbf{S}_{g}^{0})^{\top}(\mathbf{R}_{g}^{0})^{\top},
    \quad
    \mathbf{S}_{g}^{0}=\operatorname{diag}(\bm{s}_{g}^{0}),
    \label{eq:gaussian_representation}
\end{equation}
where $\bm{\mu}_{g}^{0}\in\R^{3}$ is the Gaussian center,
$\mathbf{R}_{g}^{0}\in\mathrm{SO}(3)$ and
$\bm{s}_{g}^{0}\in\R_{+}^{3}$ define its covariance,
$\alpha_{g}$ is its opacity, and $\bm{c}_{g}$ contains its spherical harmonic
appearance coefficients.

After the cut-aware splitting described in
Appendix~\ref{app:gaussian_splitting}, we evaluate the neural skinning weights
$\W_{i}^{\Gamma}(\bm{\mu}_{g}^{0})$ at the rest center of every resulting
Gaussian. Following the deformation map in
Eq.~(\plaineqref{eq:skinning_map}), the corresponding local affine
transformation is:
\begin{equation}
    \mathbf{T}_{g}(\dofs)
    =
    \left[\mathbf{A}_{g}(\dofs)\;\bm{t}_{g}(\dofs)\right]
    =
    \left[\mathbf{I}_{3}\;\mathbf{0}\right]
    +
    \sum_{i=1}^{\NumHandle}
    \W_{i}^{\Gamma}(\bm{\mu}_{g}^{0})\dofsMat_{i},
    \label{eq:gaussian_affine_map}
\end{equation}
where $\mathbf{A}_{g}\in\R^{3\times3}$ and
$\bm{t}_{g}\in\R^{3}$ are the linear and translational components,
respectively. At each simulation step, the current reduced-order coordinates
update the Gaussian center and covariance as:
\begin{equation}
    \bm{\mu}_{g}(\dofs)
    =
    \mathbf{A}_{g}(\dofs)\bm{\mu}_{g}^{0}+\bm{t}_{g}(\dofs),
    \qquad
    \bm{\Sigma}_{g}(\dofs)
    =
    \mathbf{A}_{g}(\dofs)\bm{\Sigma}_{g}^{0}
    \mathbf{A}_{g}(\dofs)^{\top}.
    \label{eq:gaussian_kernel_deformation}
\end{equation}
The opacity and spherical harmonic coefficients retain their rest values. The
skinning weights are evaluated once after the cut-dependent splitting, whereas
the local affine transformations are updated from the current reduced-order
coordinates at every simulation step.

\subsection{Internal-Free Uniform Gaussian Regularization}
\label{app:gaussian_regularization}

Standard 3DGS reconstruction is supervised by external views and can retain
redundant internal Gaussians. These primitives
may become visible as floaters after large deformation. Moreover, highly
anisotropic or excessively large Gaussian kernels can produce needle-like
artifacts. We therefore adopt the Internal-Free Uniform Gaussian
Regularization introduced by MeGAS~\citep{yang2026megas} before physical
simulation.

For each Gaussian, we record its maximum alpha-blending contribution
$w_{g}^{\max}$ over all pixels in the training views and remove primitives whose
contribution is below a threshold $\tau_{\mathrm{prune}}$:
\begin{equation}
    \mathcal{G}'
    =
    \left\{
        \mathcal{G}_{g}\in\mathcal{G}
        \;\middle|\;
        w_{g}^{\max}>\tau_{\mathrm{prune}}
    \right\}.
    \label{eq:gaussian_pruning}
\end{equation}
Let $s_{g}^{1}\geq s_{g}^{2}\geq s_{g}^{3}$ denote the ordered principal
scales of $\mathcal{G}_{g}$. To suppress needle-like kernels, we penalize an
excessive ratio between the two largest principal scales with the following loss:
\begin{equation}
    \mathcal{L}_{\mathrm{aniso}}
    =
    \frac{1}{|\mathcal{G}'|}
    \sum_{\mathcal{G}_{g}\in\mathcal{G}'}
    \max\!\left(
        \frac{s_{g}^{1}}{s_{g}^{2}}-a,\,0
    \right),
    \label{eq:gaussian_anisotropy}
\end{equation}
where $a$ is the anisotropy threshold. We additionally clamp the principal
scales component-wise as
$\bm{s}_{g}\leftarrow\min(\bm{s}_{g},\tau_{\mathrm{scale}})$ to prevent
excessively large kernels. After pruning, the remaining Gaussian primitives are
fine-tuned with the original 3DGS reconstruction objective.

\subsection{Efficient and Visually Consistent 3D Gaussian Splitting}
\label{app:gaussian_splitting}

An anisotropic Gaussian intersected by a cut surface can extend across both
sides of the cut and blur the resulting boundary. For every cut introduced
during simulation, we therefore identify the intersected Gaussians from the cut
position and process them with EVSplitting~\citep{feng2024evsplitting} before
evaluating their neural skinning weights. Gaussians outside the finite extent
of the cut remain unchanged.

Locally, let the cut surface be represented by the plane
$\mathcal{P}_{\Gamma}=\{\refX\in\R^{3}\mid
\bm{n}_{\Gamma}^{\top}\refX+b_{\Gamma}=0\}$, where
$\bm{n}_{\Gamma}$ is a unit normal. For a Gaussian with center
$\bm{\mu}_{g}^{0}$ and covariance $\bm{\Sigma}_{g}^{0}$, we define:
\begin{equation}
    d_{g}
    =
    \bm{n}_{\Gamma}^{\top}\bm{\mu}_{g}^{0}+b_{\Gamma},
    \qquad
    \tau_{g}
    =
    \sqrt{
        \bm{n}_{\Gamma}^{\top}\bm{\Sigma}_{g}^{0}\bm{n}_{\Gamma}
    },
    \qquad
    \bm{l}_{g}
    =
    \bm{\Sigma}_{g}^{0}\bm{n}_{\Gamma}.
    \label{eq:gaussian_cut_statistics}
\end{equation}
Only Gaussians whose effective support intersects the finite cut surface are
split. Following EVSplitting, we define the mass fractions and the normalized
boundary density as:
\begin{equation}
    C_{g}^{\pm}
    =
    \frac{1}{2}
    \left(
        1\pm\operatorname{erf}
        \left(\frac{d_{g}}{\sqrt{2}\tau_{g}}\right)
    \right),
    \qquad
    D_{g}
    =
    \frac{1}{\sqrt{2\pi}}
    \exp\!\left(-\frac{d_{g}^{2}}{2\tau_{g}^{2}}\right).
    \label{eq:gaussian_split_coefficients}
\end{equation}
The parent Gaussian is replaced by two primitives on the negative and positive
sides of the cut, with opacities and centers:
\begin{equation}
    \alpha_{g}^{\pm}=\alpha_{g}C_{g}^{\pm},
    \qquad
    \bm{\mu}_{g}^{-}
    =
    \bm{\mu}_{g}^{0}
    -\frac{\bm{l}_{g}D_{g}}{\tau_{g}C_{g}^{-}},
    \qquad
    \bm{\mu}_{g}^{+}
    =
    \bm{\mu}_{g}^{0}
    +\frac{\bm{l}_{g}D_{g}}{\tau_{g}C_{g}^{+}},
    \label{eq:gaussian_split_centers}
\end{equation}
and covariances:
\begin{align}
    \bm{\Sigma}_{g}^{-}
    & =
    \bm{\Sigma}_{g}^{0}
    +
    \frac{\bm{l}_{g}\bm{l}_{g}^{\top}}{\tau_{g}^{2}}
    \left(
        \frac{d_{g}D_{g}}{\tau_{g}C_{g}^{-}}
        -
        \frac{D_{g}^{2}}{(C_{g}^{-})^{2}}
    \right),
    \\
    \bm{\Sigma}_{g}^{+}
    & =
    \bm{\Sigma}_{g}^{0}
    -
    \frac{\bm{l}_{g}\bm{l}_{g}^{\top}}{\tau_{g}^{2}}
    \left(
        \frac{d_{g}D_{g}}{\tau_{g}C_{g}^{+}}
        +
        \frac{D_{g}^{2}}{(C_{g}^{+})^{2}}
    \right).
    \label{eq:gaussian_split_covariances}
\end{align}
This closed-form construction preserves the zero-, first-, and second-order
moments of the weighted Gaussian distribution while reducing Gaussian overflow
across the cut. The spherical harmonic coefficients of the parent are copied to
both resulting primitives. Finally, we separately evaluate
$\W^{\Gamma}_{\Params}(\bm{\mu}_{g}^{-})$ and
$\W^{\Gamma}_{\Params}(\bm{\mu}_{g}^{+})$ at the two split centers. The
resulting cut-conditioned weights are then used in
Eq.~(\plaineqref{eq:gaussian_affine_map}) to drive the two Gaussian primitives
during reduced-order simulation.

\section{Details on Baseline Methods}
\label{app:baseline_methods}

\noindent\textbf{FEM.}
DiSECt~\citep{heiden2021disect} prescribes the complete cut surface before simulation
and duplicates every tetrahedron intersected by this surface. Virtual nodes are
inserted at the intersections between the cut surface and tetrahedral edges,
producing independent element copies on the two sides of the cut. Pairs of
virtual nodes originating from the same edge are connected by cutting springs.
The knife is represented by a signed-distance field, and penalty-based contact
forces are evaluated between the knife and the intersected edge segments. As
the knife loads the interface, the corresponding spring stiffness is reduced
in proportion to the contact-force magnitude. Progressive weakening of these
springs provides a continuous damage model, and material separation occurs as
their stiffness approaches zero.

\noindent\textbf{MPM.}
The CulinaryCut simulator~\citep{koh2026culinarycut} uses the moving-least-squares
material point method (MLS-MPM).
The deformable body is represented by Lagrangian material points coupled
through a background Eulerian grid, with each point carrying its deformation
gradient and a scalar damage state. Particle mass and momentum are transferred
to the grid, where corotated elasticity, $J_{2}$ plasticity, and contact are
evaluated before the updated state is transferred back to the particles. The
knife is represented as a signed-distance collider, and its momentum exchange
with the material determines the contact impulse. The resulting local damage
evolution reduces the material resistance along the knife trajectory and
allows the particle representation to separate without conforming remeshing,
thereby producing the cut topology through the particle--grid dynamics.

\section{Robot Interaction Simulation}
\label{app:robot_interaction}

To couple NeuralCut with articulated robot manipulation, we use
gripper-equipped robot configurations from RoboTwin~2.0~\citep{chen2025robotwin}.
Each robot is loaded from its URDF as a fixed-base articulated model, retaining
the collision geometry of each link. We specify a sequence of end-effector key
poses for approach, contact, and cutting or dragging, and interpolate the target
pose over time. In bimanual scenes, the two manipulators are controlled
independently, allowing one gripper to stabilize the object while the other
executes the prescribed interaction.

At each frame, a Jacobian-based inverse-kinematics controller maps the
six-dimensional end-effector pose error $\bm{\xi}_{t}$ to the target joint
velocities:
\begin{equation}
    \dot{\bm{q}}_{t}^{\mathrm{tar}}
    =
    \mathbf{J}_{t}^{\dagger}\bm{\xi}_{t}
    +
    \left(\mathbf{I}-\mathbf{J}_{t}^{\dagger}\mathbf{J}_{t}\right)
    k_{\mathrm{ns}}\left(\bm{q}_{\mathrm{ref}}-\bm{q}_{t}\right),
    \label{eq:robot_inverse_kinematics}
\end{equation}
where $\mathbf{J}_{t}$ is the end-effector spatial Jacobian,
$\mathbf{J}_{t}^{\dagger}$ is its pseudoinverse, and the null-space term
regularizes the arm toward a reference posture $\bm{q}_{\mathrm{ref}}$. The
finger joints are driven directly by the prescribed gripper state. We first
advance the robot articulation and then evaluate contacts between the updated
link geometries and the deformable object. The resulting interaction forces are
incorporated into the reduced-order implicit solve, coupling the robot motion
with the cut-conditioned deformation simulated by NeuralCut.

\section{Cross-Object Generalization}
\label{app:cross_object_generalization}

\noindent\textbf{3D Shape VAE.} A pretrained 3D shape VAE represents object
geometry in a shared latent space. 3DShape2VecSet represents a 3D neural field
with a compact set of latent tokens~\citep{zhang20233dshape2vecset}, and
Michelangelo adopts this transformer-based design in its shape
VAE~\citep{zhao2023michelangelo}. Given the preprocessed surface samples
described in Appendix~\ref{app:data_preprocessing}, farthest point sampling selects
a sparse set $\mathbf{P}_{s}$ from the dense point cloud $\mathbf{P}_{d}$.
These sparse points aggregate the dense surface geometry through
cross-attention, after which $K$ self-attention blocks produce the latent set
$\mathbf{F}_{s}\in\R^{M\times d}$:
\begin{equation}
    \mathbf{C}_{s}=\mathrm{CrossAttn}
    \!\left(\gamma(\mathbf{P}_{s}),\gamma(\mathbf{P}_{d})\right),
    \qquad
    \mathbf{F}_{s}=\mathrm{SelfAttn}^{(1:K)}(\mathbf{C}_{s}),
    \label{eq:cross_object_shape_encoding}
\end{equation}
where $\gamma$ denotes point-wise positional encoding. The geometry decoder
refines $\mathbf{F}_{s}$ and conditions each spatial query $\refX\in\R^{3}$ on
the resulting tokens to predict its occupancy:
\begin{equation}
    \widehat{o}(\refX)
    =
    f_{\mathrm{geo}}
    \!\left(
        \mathrm{CrossAttn}
        \!\left(\gamma(\refX),
        \mathrm{SelfAttn}_{\mathrm{dec}}(\mathbf{F}_{s})\right)
    \right).
    \label{eq:cross_object_shape_decoding}
\end{equation}
The encoder and geometry decoder are jointly pretrained through occupancy
reconstruction and variational latent regularization. We use the pretrained
Michelangelo configuration with 4,096 surface samples, $M=256$ latent tokens
of dimension $d=768$, and $K=8$ self-attention blocks.

\noindent\textbf{PhysSkin-Based Cut-Conditioned Skinning Model.}
PhysSkin~\citep{lei2026physskin} builds cross-object generalization on the
pretrained 3D shape VAE by discarding its geometry decoder, freezing the
Michelangelo encoder, and using $\mathbf{F}_{s}$ as the object-specific
geometry condition. It then decodes $\mathbf{F}_{s}$ into spatially continuous
neural skinning fields. First, $m$ learnable handle queries
$\mathbf{Q}_{h}\in\R^{m\times d}$ extract the handle latents
$\mathbf{F}_{h}\in\R^{m\times d}$. A second cross-attention block then
produces a point-wise feature $\mathbf{F}_{p}(\refX)\in\R^{d}$ for each
$\refX\in\Domain$:
\begin{equation}
    \mathbf{F}_{h}
    =
    \mathrm{CrossAttn}
    \!\left(
        \mathbf{Q}_{h},\mathrm{SelfAttn}(\mathbf{F}_{s})
    \right),
    \qquad
    \mathbf{F}_{p}(\refX)
    =
    \mathrm{CrossAttn}
    \!\left(\gamma(\refX),\mathbf{F}_{h}\right).
    \label{eq:cross_object_skinning_features}
\end{equation}
This two-stage decoder transfers the object-level shape representation to
spatially varying skinning features through a compact set of learned handles.

To support varying cut configurations while preserving the pretrained shape
representation, we retain PhysSkin's ResNet-based skinning decoder and
introduce the cut condition only after its final ResNet block. Let
$\mathbf{f}_{\Params}(\refX;\mathbf{P})$ denote its output feature. The
cut-conditioned neural skinning weights are computed as:
\begin{align}
    \mathbf{f}_{\Params}(\refX;\mathbf{P})
    &={}
    \mathrm{ResNet}_{\Params}
    \!\left(
        \mathbf{F}_{p}(\refX)\oplus\gamma(\refX)
    \right),
    \label{eq:cross_object_decoder_feature} \\
    \W_{\Params}^{\Gamma}(\refX;\mathbf{P})
    &={}
    f_{\mathrm{out},\Params}
    \!\left(
        \mathbf{f}_{\Params}(\refX;\mathbf{P})
        \oplus
        \gamma_{L}\!\left(H_{\Gamma}(\refX)\right)
    \right),
    \label{eq:cross_object_skinning_decoder}
\end{align}
where $\oplus$ denotes concatenation and $f_{\mathrm{out},\Params}$ is the
output layer. The notation
$\W_{\Params}^{\Gamma}(\refX;\mathbf{P})\in\R^{m}$ explicitly indicates its
dependence on the input object. The pretrained shape encoder and the
attention-based feature decoder remain unchanged. We train the model on RigNet
using the same data-free objective as in
Sec.~\ref{sec:physics_informed_learning}.

\clearpage
\section{Additional Qualitative Results}
\label{app:additional_results}

\begin{figure}[!htbp]
    \centering
    \includegraphics[width=\textwidth,pagebox=cropbox]{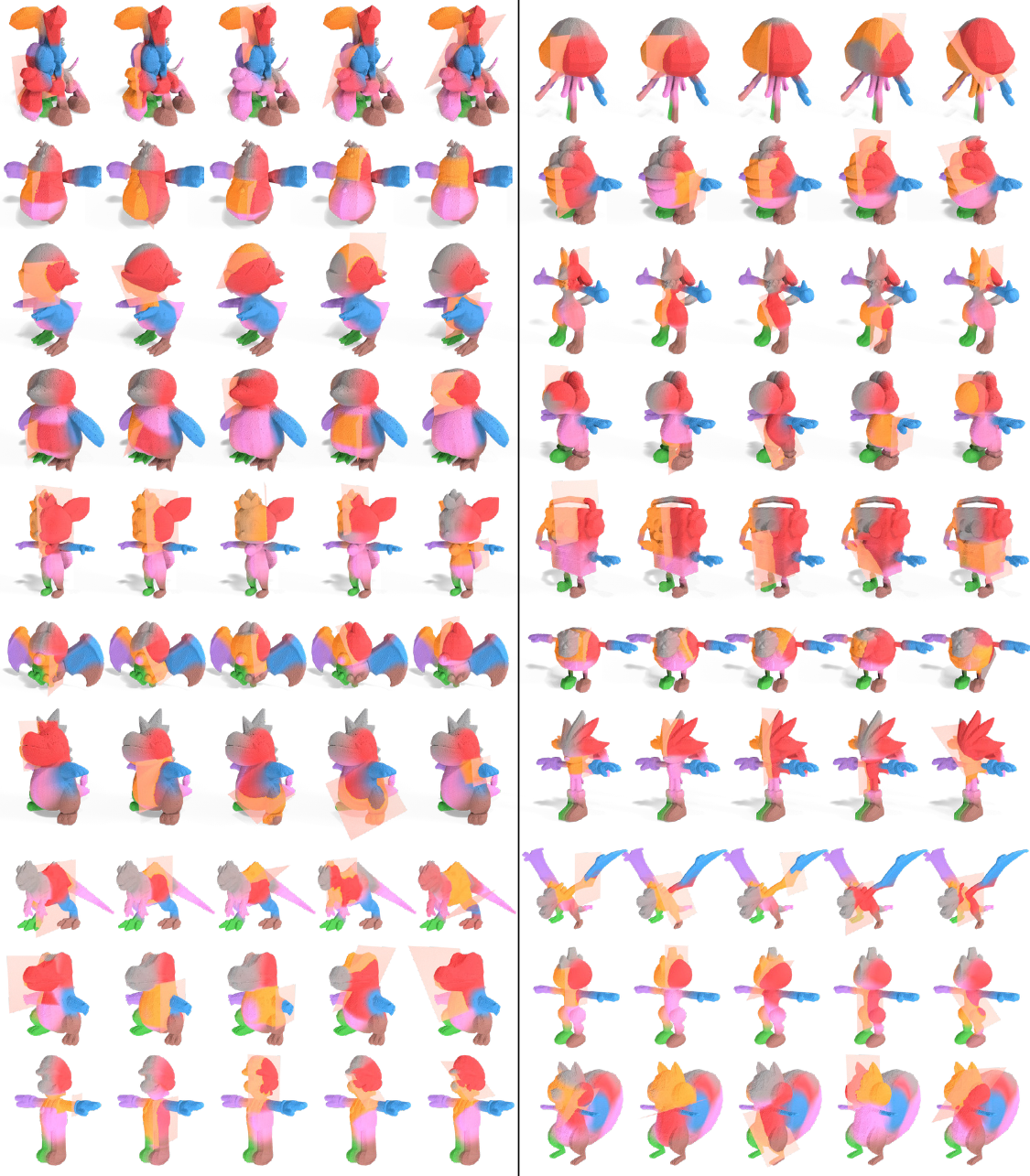}
    \caption{Additional qualitative results on Transformer-based cross-object
    generalization across diverse shapes and cut configurations.}
    \label{fig:appendix_skin}
\end{figure}

\noindent\textbf{Cross-Object Generalization.}
Fig.~\ref{fig:appendix_skin} presents additional cut-conditioned skinning
fields from the Transformer-based extension across diverse 3D shapes and cut
configurations.

\begin{figure}[!htbp]
    \centering
    \includegraphics[width=\textwidth,pagebox=cropbox]{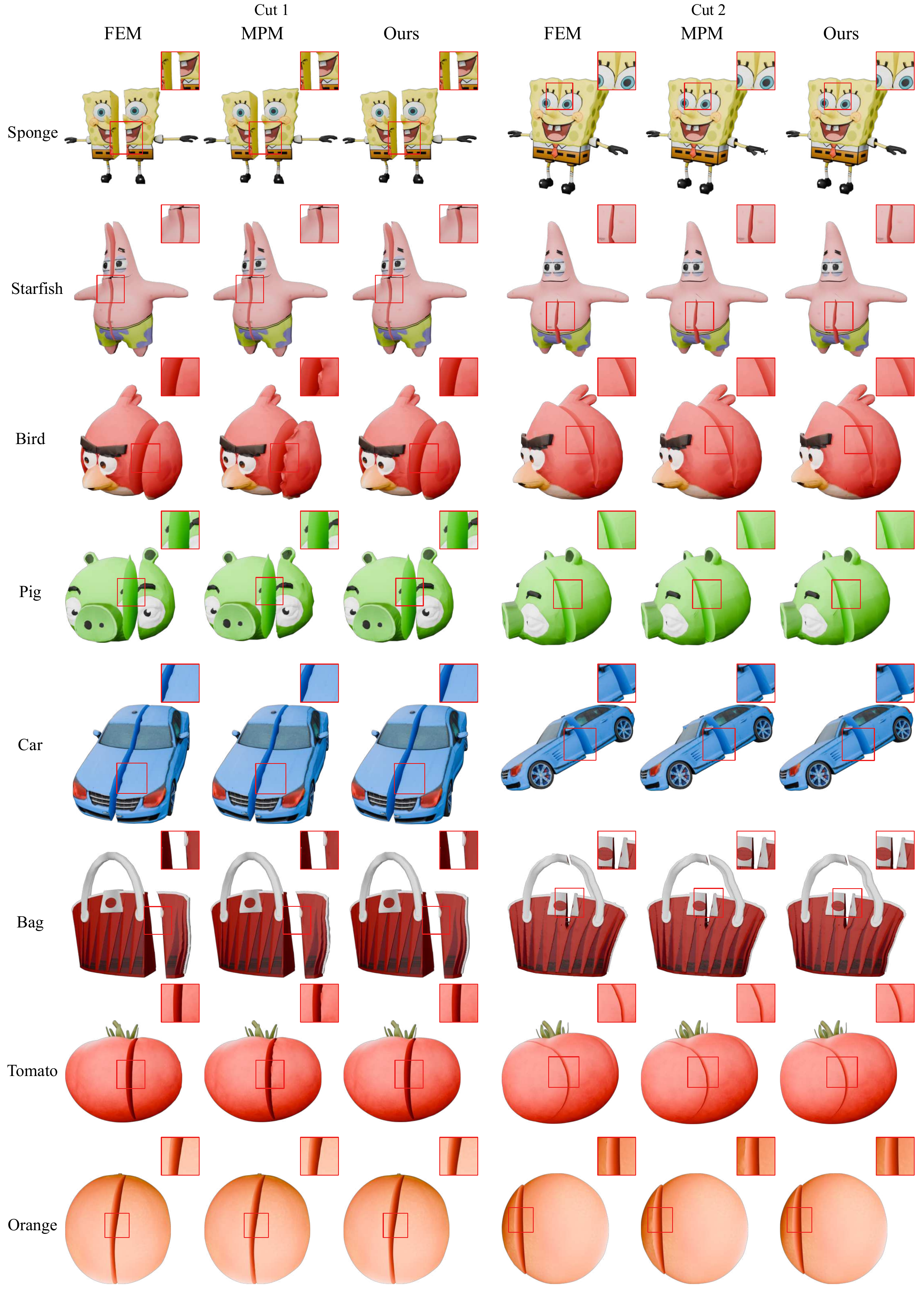}
    \caption{Additional qualitative comparisons with full-space
    FEM~\citep{heiden2021disect} and MPM~\citep{koh2026culinarycut} under different
    cut configurations.}
    \label{fig:appendix_fem_mpm}
\end{figure}

\noindent\textbf{Comparison with Full-Space Solvers.}
Fig.~\ref{fig:appendix_fem_mpm} presents additional qualitative comparisons of
NeuralCut, full-space FEM, and MPM under different cut configurations.

\begin{figure}[!htbp]
    \centering
    \includegraphics[width=\textwidth,pagebox=cropbox]{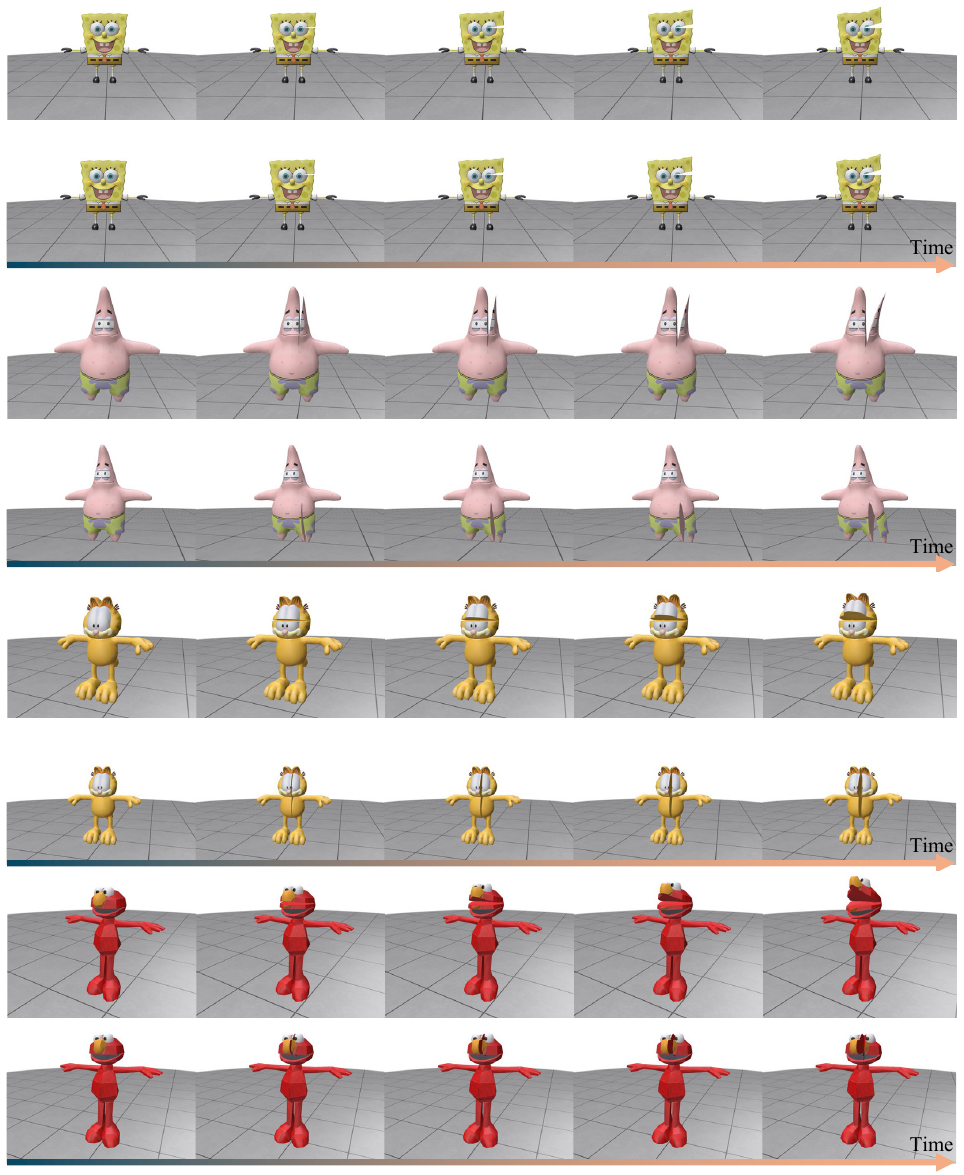}
    \caption{Interactive GUI results for reduced-order cut simulation.
    \textbf{Please refer to the supplementary video for
    dynamic results.}}
    \label{fig:appendix_fig_gui1}
\end{figure}

\begin{figure}[!htbp]
    \centering
    \includegraphics[width=\textwidth,pagebox=cropbox]{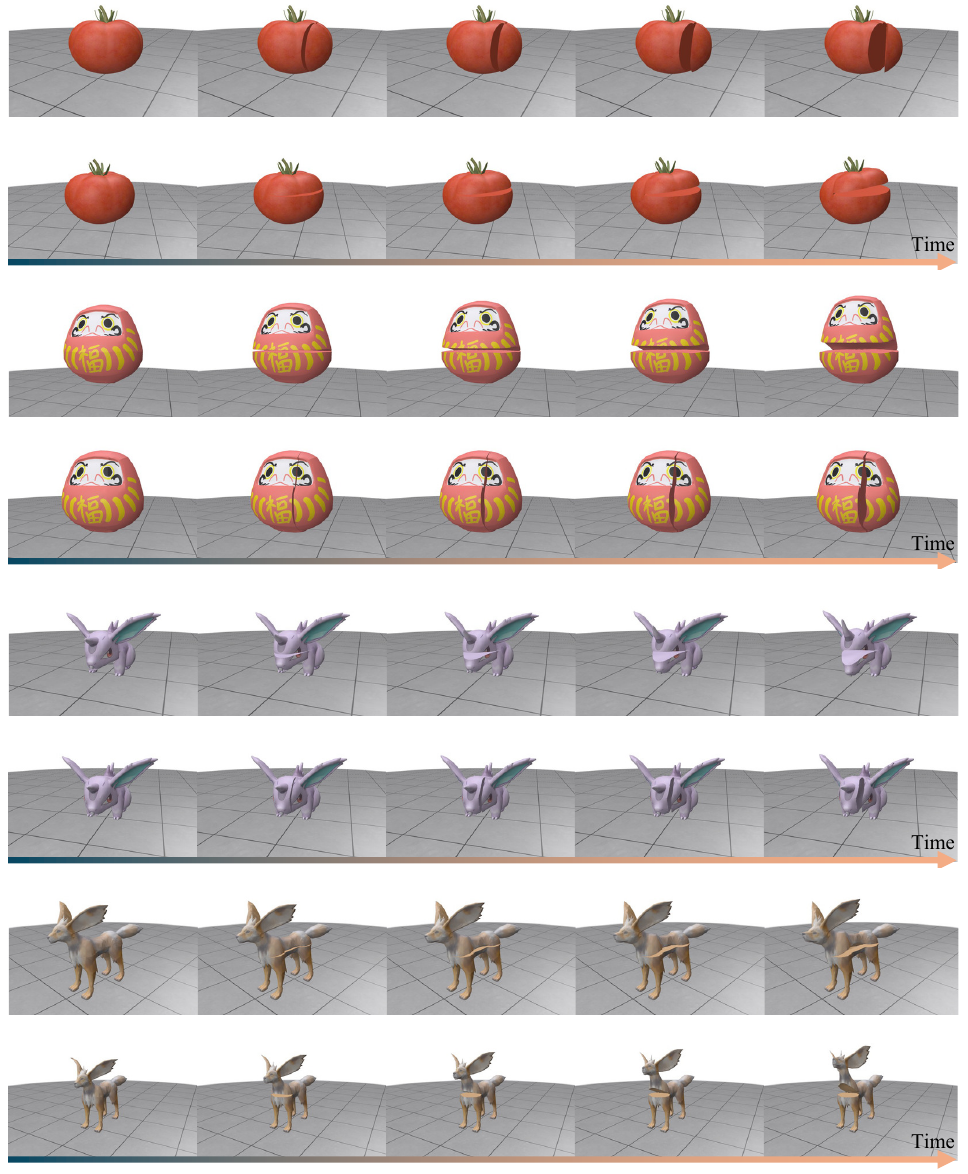}
    \caption{Interactive GUI results for reduced-order cut simulation.
    \textbf{Please refer to the supplementary video for
    dynamic results.}}
    \label{fig:appendix_fig_gui2}
\end{figure}

\begin{figure}[!htbp]
    \centering
    \includegraphics[width=\textwidth,pagebox=cropbox]{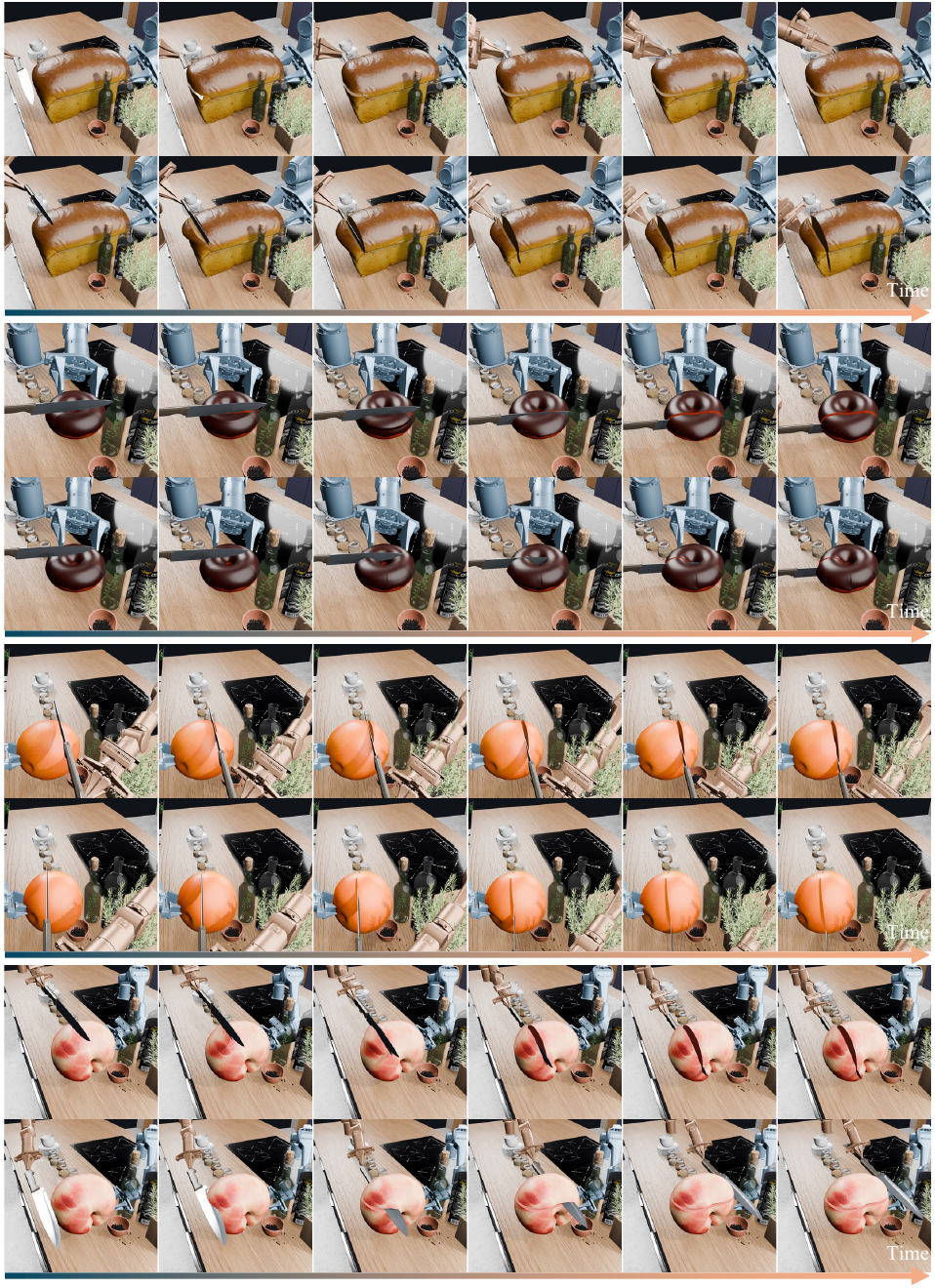}
    \caption{Additional results on reduced-order cut simulation coupled with
    robot interaction.
    \textbf{Please refer to the supplementary video for dynamic results.}}
    \label{fig:appendix_robot_cut_v2}
\end{figure}

\begin{figure}[!htbp]
    \centering
    \includegraphics[width=\textwidth,pagebox=cropbox]{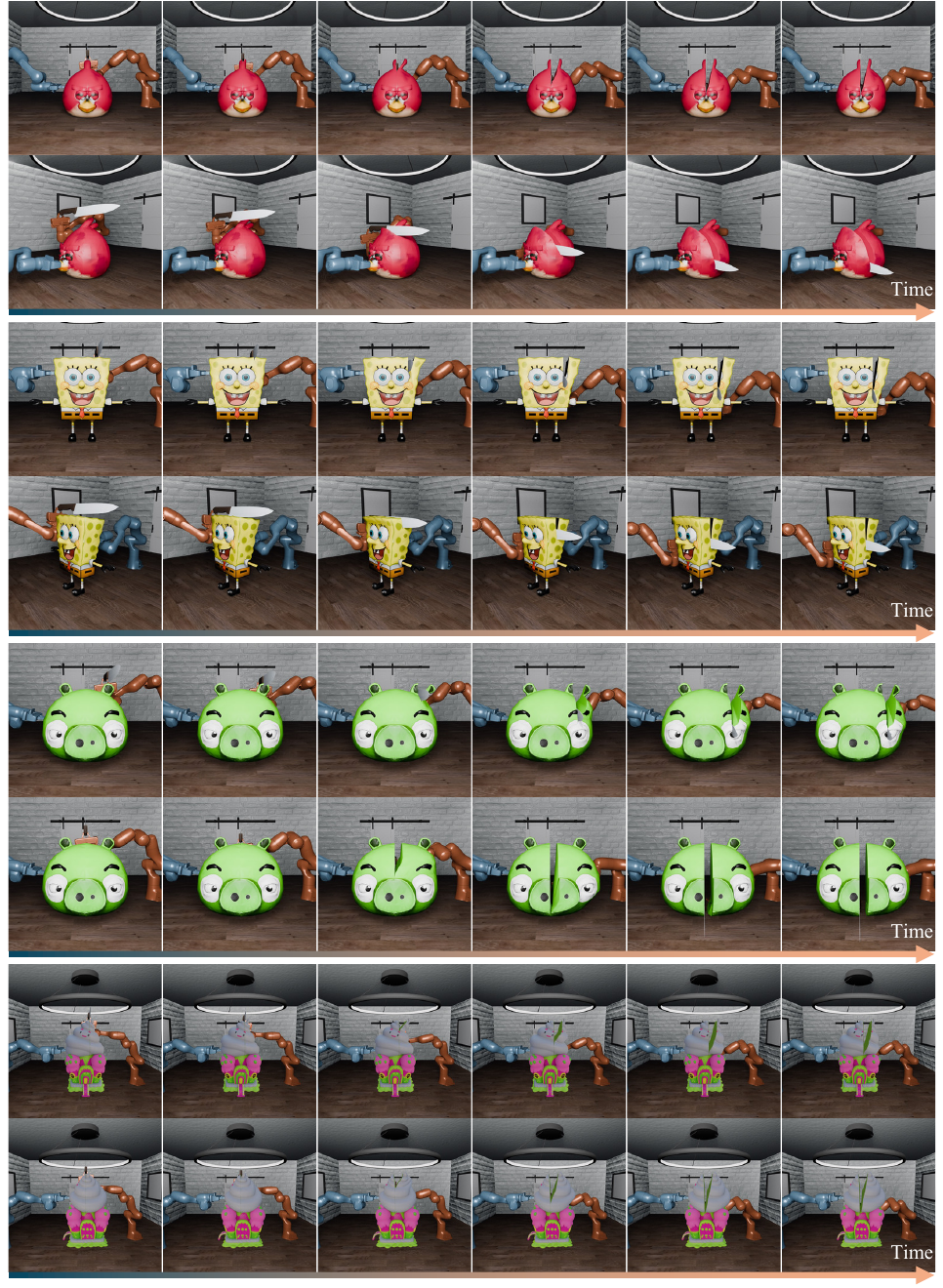}
    \caption{Additional results on reduced-order cut simulation coupled with
    robot interaction.
    \textbf{Please refer to the supplementary video for dynamic results.}}
    \label{fig:appendix_robot_cut}
\end{figure}

\begin{figure}[!htbp]
    \centering
    \includegraphics[width=\textwidth,pagebox=cropbox]{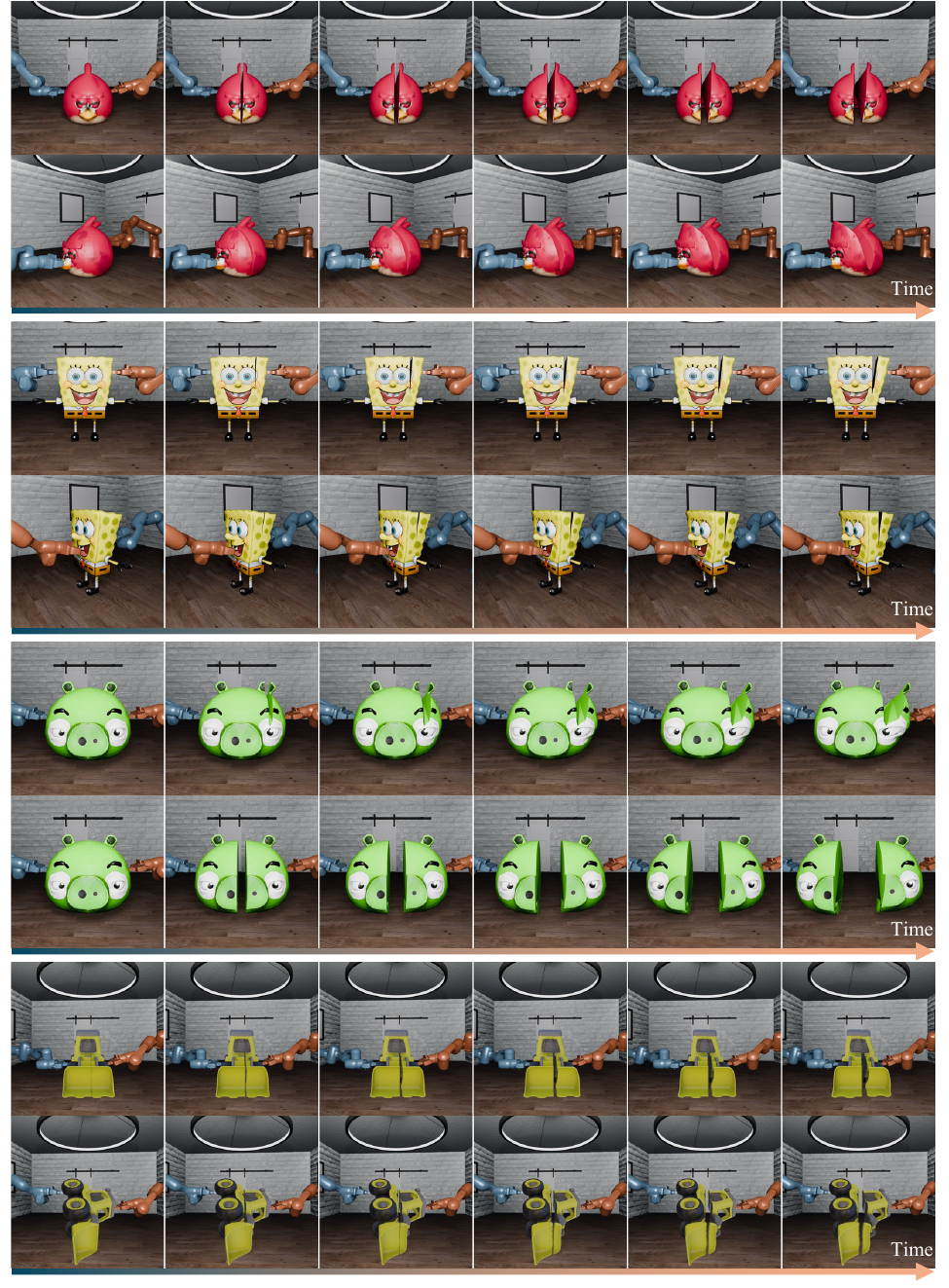}
    \caption{Additional results on reduced-order cut simulation coupled with
    robot interaction.
    \textbf{Please refer to the supplementary video for dynamic results.}}
    \label{fig:appendix_robot_drag}
\end{figure}

\noindent\textbf{Interactive Simulation.}
Figs.~\ref{fig:appendix_fig_gui1}--\ref{fig:appendix_fig_gui2} present
interactive GUI simulations, while
Figs.~\ref{fig:appendix_robot_cut_v2}--\ref{fig:appendix_robot_drag} show
robot interaction simulations.

\end{document}